\documentclass[preprint,12pt,nopreprintline]{elsarticle}

\usepackage[left=2.50cm,right=2.50cm,top=2.50cm,bottom=2.50cm]{geometry}
\usepackage{amsmath,amssymb,amsfonts,bm,mathtools}
\usepackage{booktabs,array,multirow}
\usepackage{graphicx}
\usepackage{float}
\usepackage{subcaption,placeins,needspace}
\DeclareCaptionFont{theorylabel}{\fontsize{9}{11}\selectfont}
\usepackage{xcolor}
\usepackage{hyperref}
\usepackage{cleveref}

\graphicspath{{./}}
\newlength{\FigFourAWidth}
\newlength{\FigFourBWidth}
\newlength{\FigFourCWidth}
\newlength{\FigFourHeight}
\newlength{\FigFullWidth}
\newlength{\FigSixWidth}
\newlength{\FigSixHeight}

\hypersetup{colorlinks=true,linkcolor=blue,citecolor=blue,urlcolor=blue}
\newcommand{\ii}{\mathrm{i}}
\newcommand{\dd}{\mathrm{d}}
\newcommand{\e}{\mathrm{e}}
\newcommand{\T}{\mathsf{T}}
\newcommand{\Hh}{\mathsf{H}}
\newcommand{\bs}[1]{\bm{#1}}
\newcommand{\mat}[1]{\mathbf{#1}}
\newcommand{\norm}[1]{\left\lVert#1\right\rVert}

\begin{document}
\makeatletter\check@mathfonts\makeatother
\begin{frontmatter}

\title{Broadband elastodynamic response of roads to moving loads via exact reuse of dynamic stiffness}

\author[china1,lux,china2]{Hao~Hong}
\author[china1,china2]{Bei~Zhang}
\author[china1,china2]{Quansheng~Zang}
\author[china1,china2]{Shuo~Xu}
\author[Exeter]{Hussein~Rappel}
\author[china1,china2]{Yanhui~Zhong\fnref{ind1}\corref{cor1}}
\author[lux]{St\'ephane~P.~A.~Bordas}

\address[china1]{School of Water Conservancy and Transportation, Zhengzhou University, Zhengzhou 450001, China}
\address[lux]{Team Legato, Department of Engineering, Faculty of Science, Technology and Medicine, University of Luxembourg, Luxembourg}
\address[china2]{International Joint Research Center of Trenchless Technology for Underground Infrastructures, Zhengzhou 450001, China}
\address[Exeter]{Department of Engineering, Faculty of Environment, Science and Economy, University of Exeter, Exeter, UK}

\cortext[cor1]{Corresponding author}

\fntext[ind1]{zhong\_yanhui@163.com}

\begin{abstract}
Under moving loads, road sections can have similar near-surface deflections yet markedly different internal stresses. In broadband 2.5D analysis, evaluating each frequency--wavenumber state independently repeats the costly evolution of each element's dynamic stiffness. We establish two operator identities for exact reuse across frequencies and elements in high-order scaled-boundary isogeometric analysis. With frequency-independent material data, two radial--spectral invariants yield an exact path-closure condition. A steadily translating load selects a characteristic ray, so one nonlinear trajectory per bounded element serves all requested frequencies. Graded covariance of the complete seven-coefficient local operator extends to the nonlinear dynamic-stiffness family, allowing each admissible class to share one representative trajectory. The composed reductions retain every requested full-order spectral state and extend to interior displacement, strain and stress under the physical-field covariance certificate. Relative $L_2$ errors against independent half-space references are below $0.046\%$ for all eight surface-displacement histories, and operator comparisons reproduce independent evaluation to numerical tolerances. In a matched five-observation workload, characteristic and composed recovery reduce total time by factors of $40.1$ and $62.6$, respectively, relative to independent evaluation. In a heterogeneous road, a weak band deforms more and carries less vertical compression. Its same-mesh replacement reuses existing bounded trajectories. Within a $150$~Hz band, equal-area cavities with exact rational walls change the near-surface deflection envelope by at most $3.8\%$ but concentrate vertical compression and longitudinal shear in the webs. The peak magnitude of this shear stress is $39$--$53$~kPa at the midpoint of the central web and $20$~kPa at the same point in the solid section.
\end{abstract}


\end{frontmatter}

\section{Introduction}

Moving loads generate three-dimensional wave fields even when the geometry and material distribution are invariant along the direction of travel. Such longitudinal invariance motivates 2.5D formulations, in which the cross-section is discretized while the invariant direction is represented spectrally. Classical finite/infinite-element and wavenumber finite/boundary-element formulations established this route for moving-load and railway-ground problems \citep{YangHung-59,ShengJonesThompson2006_WavenumberFEBE}. The spatial reduction is substantial, but broadband time-history reconstruction still requires complex amplitudes and phases at many frequency--wavenumber states, so its cost is governed by repeated full-order spectral evaluations across the requested band. In heterogeneous roadbeds and hollow road sections, the response of interest also includes the redistribution of normal and longitudinal shear stresses around material interfaces and cavities.

One line of development has reduced the cost or increased the fidelity of individual spectral states by improving the representation of the cross-section and the unbounded medium. Layered-halfspace Green functions in 2.5D finite element--boundary element (FE--BE) analysis avoid discretization of the free surface and layer interfaces and reduce the boundary model \citep{FrancoisEtAl2010_25DFEBE}; finite element--scaled-boundary coupling links bounded regions directly to semi-infinite ground \citep{YaseriBazyarJavady-XX}; and wavenumber FE--BE models support detailed tunnel--ground systems and measurement-based validation \citep{JinThompson-XX}. Coupled isogeometric and scaled-boundary isogeometric analysis (SBIGA) formulations use non-uniform rational B-spline (NURBS) representations for 2.5D soil--tunnel analysis \citep{YangLi2021IGASBIGA}. More specialized representations can make the state solve still cheaper: a wavenumber finite-element and transfer-matrix coupling is highly efficient when the ground is represented as horizontally layered \citep{ChengEtAl2018_25DFETransferMatrix}, while a NURBS-trace infinite-element formulation reduces the exterior cost without scaled-boundary far-field dynamic-stiffness construction \citep{Zhong2026NURBSTrace}. These developments address an important part of the computational problem, but their broadband use remains organized around a family of spectral states.

A second line of work targets the number or cost of repeated spectral evaluations. Transform-window and frequency-increment selection controls the cost and reliability of inverse reconstruction \citep{LiangEtAl2017_FourierParameterSelection25D}; efficient wavenumber sampling reduces the retained spectral workload \citep{ZhuEtAl2019_EfficientWavenumberSampling,WangEtAl2022_EfficientTimeFrequency25D}; and reduced two-dimensional Hermite interpolation reconstructs response data from a smaller set of frequency--wavenumber evaluations \citep{WangRuiEtAl2023_Reduced2DHermite}. More recently, reduced-basis models have been constructed from precomputed frequency- and wavenumber-domain solutions \citep{WangEtAl2025_25DFEM_RBM}; that study reported an approximately \(75\%\) reduction in computational effort, with accuracy depending on the number and spacing of the precomputed solutions. These strategies make selected states cheaper, reduce the number of directly evaluated states, or approximate unsolved states from sampled information. Exact operator identities among the retained full-order dynamic-stiffness states would complement these strategies, because they remove repeated full-order evolution while every requested broadband output state is retained.

The scaled-boundary finite element method (SBFEM) provides the structure for such identities: its semi-analytical radial coordinate expresses dynamic stiffness as a nonlinear radial operator flow. The elastodynamic foundations of this construction established radial similarity and dynamic stiffness \citep{SongWolf1997_SBFEMElastodynamics,SongWolf2000Primer}, together with frequency-domain evolution and unbounded-media treatment \citep{WolfSong2001SBFEM,Song2009_SBFEMStructuralDynamics}; the broader theory is consolidated in \citep{Song2018SBFEMBook}. The present study adopts a high-order 2.5D SBIGA framework, in which NURBS-compatible boundary traces describe geometry and displacement through unit-weight polynomial spans or supported rational curved spans. Temporal frequency and longitudinal wavenumber enter the resulting coefficient family with a definite grading. This grading connects radial evolution to joint spectral variation and supplies the operator structure for the two exact reductions.

The same formulation also exposes a second source of exact structure in local operator space. High-order quadtree S-elements support local refinement, while recurring octree patterns and geometrically similar subdomains have already been used to reuse local matrix data \citep{Man2014QuadtreeSBFEM,ZhangEtAl2021PatternSBFEM}; geometrical similarity has likewise been exploited in time-domain wave propagation \citep{QuEtAl2022_SBFEMTimeDomain}. B\'ezier extraction supplies an element-level data structure for spline traces \citep{Borden2011BezierExtraction}, while NURBS-based scaled-boundary formulations accommodate curved and trimmed geometries \citep{Li2024NQSBFEM,ZangEtAl2024TrimmedSBIGA}. Extending such reuse from local matrices to broadband dynamic stiffness requires an operator equivalence criterion that accounts for material identity, trace ordering, orientation, odd-wavenumber terms and scale exponents across the complete coefficient family. It further requires covariance of the full graded local operator to be inherited by its nonlinear two-parameter dynamic-stiffness solution family.

The present work establishes two complementary exact full-order reductions for 2.5D moving-load analysis: characteristic-path evolution and covariance-based recovery across local-operator families. Both retain the requested broadband spectral states. First, the joint radial--spectral dependence of the physical dynamic-stiffness operator is shown to factor through two invariants, yielding a total-path residual and an exact compatibility condition; the constant-speed moving-load ray is then identified as a characteristic of the operator equation. Second, graded covariance of the complete seven-coefficient local operator is shown to propagate to the full nonlinear two-parameter dynamic-stiffness family, allowing every admitted member to be recovered from a representative trajectory. Under the physical-field covariance certificate, the characteristic and canonical relations extend to the recovered interior displacement, strain and stress, so the same class-representative trajectories determine both boundary dynamics and interior fields.

Because the two reductions act on different sources of repetition, they compose on the same bounded dynamic-stiffness evolution. For \(N_f\) requested positive frequencies and \(N_e\) bounded S-elements, the number of expensive bounded trajectory evolutions is reduced from \(N_fN_e\) independent frequency--element calculations to \(N_e\) characteristic trajectories and subsequently to \(N_{\mathrm{class}}\) representative trajectories. Exterior treatment, assembly, global solution and Fourier reconstruction remain common work, so the resulting efficiency is assessed through both operator-level verification and matched end-to-end broadband calculations.

The remainder of this paper is structured as follows. Section~\ref{sec:formulation} presents the high-order 2.5D SBIGA formulation. Section~\ref{sec:spectral_path} derives the exact characteristic-path closure from radial--spectral similarity, and Section~\ref{sec:covariance} establishes covariance of local dynamic-stiffness operator families and composes the two reductions. Section~\ref{sec:numerical_assessment} presents the numerical validation and computational assessment, followed by two broadband road applications, a same-mesh material control and hollow sections with exact rational cavity walls. Section~\ref{sec:conclusions} summarizes the principal findings and scope.

\section{High-order 2.5D scaled-boundary isogeometric formulation}
\label{sec:formulation}

\begin{figure}[!htbp]
\centering
\captionsetup{font=footnotesize,skip=5pt}
\begin{minipage}{0.85\linewidth}
\centering
\captionsetup[subfigure]{font=theorylabel,skip=3pt,justification=centering}
\begin{subfigure}[t]{0.485\linewidth}
\centering\includegraphics[width=\linewidth]{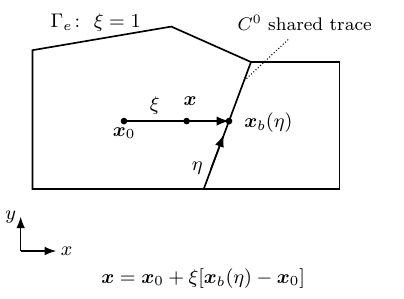}
\caption{Element and physical boundary trace.}
\end{subfigure}\hfill
\begin{subfigure}[t]{0.485\linewidth}
\centering\includegraphics[width=\linewidth]{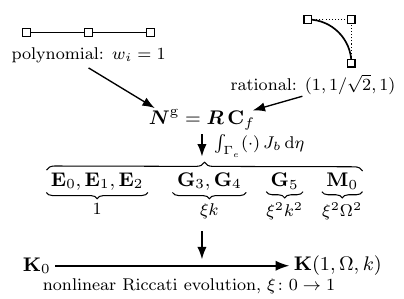}
\caption{Trace specializations and local operator.}
\end{subfigure}
\end{minipage}
\hypersetup{linkcolor=black,citecolor=black}
\caption{Schematic construction of the high-order 2.5D SBIGA bounded operator. (a) The scaling centre $\bs x_0$ and the boundary $\Gamma_e$ at $\xi=1$, parametrized by $\eta$, define the radial mapping; shared trace unknowns enforce $C^0$ interface continuity. (b) Unit-weight polynomial and rational spans, with control points shown as squares, share Bernstein--B\'ezier extraction with the weight-corrected physical-trace map $\mat C_f$ of \eqref{eq:rational_field_extraction}, which reduces here to an identity or reversal of shared edge coefficients; the curved example is the exact quadratic rational quarter-circle. Boundary integration gives the seven fixed coefficient matrices \eqref{eq:unit_wavenumber_coefficients}. The braces give the radial--spectral factors with which they enter the nonlinear Riccati equation \eqref{eq:bounded_K_riccati}, integrated from the centre value $\mat K_0$ to the physical stiffness $\mat K(1,\Omega,k)$.}
\label{fig:theory_construction}
\end{figure}

The formulation couples NURBS-compatible boundary traces, with unit-weight polynomial spans in refined straight-sided regions and rational spans on supported curved boundaries, to full-order elastodynamic operator evolution. The longitudinal Fourier transform and the scaled-boundary radial mapping produce a complete seven-coefficient family with explicit frequency--wavenumber grading, the common setting of both reductions. \Cref{fig:theory_construction} sketches its construction for a bounded local operator; the exterior coefficient tuple is assembled separately on the exterior trace.

\subsection{Spectral setting, extracted trace and scaled coordinates}
\label{subsec:transform_convention}

Let $(x,y)$ denote the computational cross-section and let $z$ be the longitudinal coordinate along which geometry and material layout are invariant.  The displacement has three components, $\bs{u}=[u_x,u_y,u_z]^{\T}$.  We use the Fourier pair
\begin{align}
 \widetilde{\bs{u}}(x,y;k,\Omega)
 &=\int_{-\infty}^{\infty}\int_{-\infty}^{\infty}
 \bs{u}(x,y,z,t)\,
 \e^{-\ii(\Omega t-kz)}\,\dd z\,\dd t,
 \label{eq:fourier_forward}\\
 \bs{u}(x,y,z,t)
 &=\frac{1}{(2\pi)^2}
 \int_{-\infty}^{\infty}\int_{-\infty}^{\infty}
 \widetilde{\bs{u}}(x,y;k,\Omega)\,
 \e^{\ii(\Omega t-kz)}\,\dd k\,\dd\Omega .
\end{align}
This transform and its signed spectral convention follow the standard 2.5D moving-load representation \citep{YangHung-59}. Consequently, longitudinal differentiation is represented by multiplication by $-\ii k$, and the second time derivative by multiplication by $-\Omega^2$.  The signed wavenumber $k$ records the longitudinal propagation direction.  Circular frequency is denoted by $\Omega$ throughout; $f=\Omega/(2\pi)$ is introduced only for frequency grids and plots.

The material tensor $\mat{D}$ may be complex symmetric, $\mat{D}^{\T}=\mat{D}$, with a frequency-independent complex modulus on each positive-frequency trajectory. Negative-frequency constitutive data are its complex conjugate, as specified in Section~\ref{subsec:realization}.  Mass density is denoted by $\varrho$; the symbol $\rho$ is reserved for the spectral-ray slope in \cref{sec:spectral_path}.  Algebraic and Hermitian transposes are written as $(\cdot)^{\T}$ and $(\cdot)^{\Hh}$, respectively.  The coefficient integrals use $(\cdot)^{\Hh}$ in the complex weak form; the Riccati and reciprocity relations use algebraic transposes.

The bounded cross-section is partitioned into star-convex S-elements, with a conforming quadtree providing local refinement in straight-sided regions \citep{Man2014QuadtreeSBFEM}.  The semi-analytical radial mapping follows the scaled-boundary construction \citep{WolfSong2001SBFEM}. For an element with scaling centre $\bs{x}_0$, a point in the cross-section is written as
\begin{equation}
 \bs{x}(\xi,\eta)=\bs{x}_0+
 \xi\,[\bs{x}_b(\eta)-\bs{x}_0],
 \qquad 0\leq\xi\leq1,
\end{equation}
where $\eta$ parametrizes the boundary and $\xi$ is the radial coordinate. The physical element boundary is $\xi=1$ and the scaling centre is approached as $\xi\rightarrow0$.  Boundary vertices are ordered so that
\begin{equation}
 J_b=x_b y_{b,\eta}-y_b x_{b,\eta}>0,
\end{equation}
with $x_b$ and $y_b$ measured from $\bs{x}_0$.

Boundary geometry and displacement use NURBS-compatible traces expressed in local B\'ezier form. B\'ezier extraction represents B-spline and NURBS traces through spanwise Bernstein polynomials and, for rational traces, positive weights \citep{Borden2011BezierExtraction}. This extraction framework also supports boundary-element discretizations with unstructured T-splines \citep{ScottEtAl2013TSplineIGABEM}. Let $p$ be the polynomial degree and $\bs{B}^{p}(\eta)$ the row of Bernstein polynomials on a local span, with $i=0,\ldots,p$ and
\[
 B_i^p(\eta)=\binom{p}{i}
 \left(\frac{1-\eta}{2}\right)^{p-i}
 \left(\frac{1+\eta}{2}\right)^{i} .
\]
For positive local weights $w_i$, define
\begin{equation}
 \begin{aligned}
 W(\eta)&=\sum_{j=0}^{p}B_j^p(\eta)w_j,\\
 R_i(\eta)&=\frac{B_i^p(\eta)w_i}{W(\eta)},\\
 R_{i,\eta}
 &=\frac{w_i\bigl(B_{i,\eta}^pW-B_i^pW_{,\eta}\bigr)}{W^2}.
 \end{aligned}
 \label{eq:rational_bernstein_basis}
\end{equation}
Write $\bs{R}$ for the row of $R_i$. For a general homogeneous-extraction representation, let $\mat{C}_h\in\mathbb{R}^{(p+1)\times n_{\mathrm{g}}}$ map a chosen block of $n_{\mathrm{g}}$ global homogeneous trace coefficients to the oriented local span. The corresponding polynomial trace basis is $\bs{B}_{\mathrm{g}}=\bs{B}^{p}\mat{C}_h$. Let $\bs{w}_{\mathrm{g}}\in\mathbb{R}^{n_{\mathrm{g}}}$ and $\bs{w}_{\mathrm{l}}\in\mathbb{R}^{p+1}$ be the global and extracted local weight vectors, with $\mat{W}_{\mathrm{g}}=\operatorname{diag}(\bs{w}_{\mathrm{g}})$ and $\mat{W}_{\mathrm{l}}=\operatorname{diag}(\bs{w}_{\mathrm{l}})$. Consistent homogeneous weight and geometry extraction requires
\[
 \bs{w}_{\mathrm{l}}=\mat{C}_h\bs{w}_{\mathrm{g}},
 \qquad
 \mat{W}_{\mathrm{l}}\mat{X}_{\mathrm{l}}
 =\mat{C}_h\mat{W}_{\mathrm{g}}\mat{X}_{\mathrm{g}}.
\]
Here $\mat{X}_{\mathrm{g}}\in\mathbb{R}^{n_{\mathrm{g}}\times2}$ and $\mat{X}_{\mathrm{l}}\in\mathbb{R}^{(p+1)\times2}$ contain physical control-point coordinates. The source and extracted local weights are positive, so $\mat{W}_{\mathrm{l}}$ is invertible and the local rational denominator is positive. Under these consistency conditions, the weight-corrected physical-trace extraction is
\begin{equation}
 \mat{C}_f=\mat{W}_{\mathrm{l}}^{-1}\mat{C}_h\mat{W}_{\mathrm{g}}.
 \label{eq:rational_field_extraction}
\end{equation}
Here $\mat C_f\in\mathbb{R}^{(p+1)\times n_{\mathrm{g}}}$ maps physical displacement coefficients on the global trace block to local physical span coefficients. The corresponding basis and its parametric derivative are therefore
\[
 \begin{aligned}
 \bs{N}^{\mathrm{g}}&=\bs{R}\mat{C}_f,\\
 \bs{N}^{\mathrm{g}}_{,\eta}&=\bs{R}_{,\eta}\mat{C}_f.
 \end{aligned}
\]
An equivalent construction may be performed entirely in homogeneous coordinates. The orientation of this general span map is included in $\mat{C}_h$, distinct from the local coefficient-kernel convention below. The same local rational basis represents the boundary geometry,
\begin{equation}
 \begin{aligned}
 \bs{x}_b(\eta)&=\bs{R}(\eta)\mat{X}_{\mathrm{l}},\\
 \bs{x}_{b,\eta}(\eta)&=\bs{R}_{,\eta}(\eta)\mat{X}_{\mathrm{l}}.
 \end{aligned}
 \label{eq:rational_boundary_geometry}
\end{equation}
Unit weights reduce $\bs{R}$ to $\bs{B}^{p}$ and \eqref{eq:rational_field_extraction} to the usual polynomial extraction/orientation map. Straight-sided quadtree elements therefore use the polynomial specialization of the same SBIGA trace representation. The quadtree realization couples displacement traces with $C^0$ continuity across spans and S-element interfaces through shared global trace unknowns. Local control geometry, weights and extraction maps are fixed before operator evolution. Hanging locations are incorporated as polygon vertices, so that a coarse side is split into matching local edge segments sharing the corresponding global trace degrees of freedom (DOFs).

Apart from the hollow road sections of Section~\ref{subsec:section54_cavities}, which add degree-three rational spans on the curved cavity walls, the assembled applications use unit-weight polynomial $C^0$ traces. Adjacent elements share the coefficients and weights of their common edges, and each element receives them through an identity or reversal map, so \eqref{eq:rational_field_extraction} reduces to that permutation in all examples; dense extraction between different global NURBS spaces is not exercised.

The bounded coefficient kernel and radial evolution use element-local physical B\'ezier coefficients. For boundary span $s$ of element $e$, let $\mat{S}_{es}\in\{0,1\}^{(p+1)\times n_e}$ select the oriented span coefficients from the $n_e$ element-local scalar coefficients. Let $\mat{C}_e^{\mathrm{s}}\in\mathbb{R}^{n_e\times r_e}$ map the active block of $r_e$ global scalar trace coefficients to those element-local coefficients. The local and corresponding active global-trace bases are
\[
 \begin{aligned}
 \bs{N}_{es}^{\mathrm{loc}}&=\bs{R}_{es}\mat{S}_{es},\\
 \bs{N}_{es}^{\mathrm{act}}&=\bs{N}_{es}^{\mathrm{loc}}\mat{C}_e^{\mathrm{s}}.
 \end{aligned}
\]
The schematic in \Cref{fig:theory_construction} shows the general basis $\bs N^{\mathrm g}=\bs R\mat C_f$; the bounded coefficient kernel uses $\bs N_{es}^{\mathrm{loc}}$ and applies $\mat C_e^{\mathrm s}$ only at assembly. Below, $\bs{N}(\eta)$ denotes $\bs{N}_{es}^{\mathrm{loc}}$ on each span, with element and span indices suppressed, and we define
\[
 \begin{aligned}
 \mat{N}_u&=\bs{N}\otimes\mat{I}_3,\\
 \mat{N}_{u,\eta}&=\bs{N}_{,\eta}\otimes\mat{I}_3.
 \end{aligned}
\]
Here $\mat{I}_3$ is the three-dimensional identity matrix. The transformed displacement in one S-element is separated as
\begin{equation}
 \widetilde{\bs{u}}(\xi,\eta;k,\Omega)
 =\mat{N}_u(\eta)\,\bs{u}_\xi(\xi;k,\Omega).
\end{equation}
The radial vector $\bs{u}_\xi\in\mathbb{C}^{3n_e}$ contains element-local physical displacement control coefficients, and its boundary value is $\bs{b}_e:=\bs{u}_\xi(1)$.

\subsection{2.5D strain and coefficient family}

For the engineering-strain ordering $[\varepsilon_{xx},\varepsilon_{yy},\varepsilon_{zz}, \gamma_{xy},\gamma_{yz},\gamma_{zx}]^{\T}$, the transformed strain separates as
\begin{equation}
 \widetilde{\bs{\varepsilon}}
 =\mat{B}_1\bs{u}_{\xi,\xi}
 +\xi^{-1}\mat{B}_2\bs{u}_{\xi}
 +\mat{B}_3(k)\bs{u}_{\xi}.
\end{equation}
The three blocks are
\begin{equation}
 \begin{aligned}
 \mat{B}_1&=\mat{b}_1\mat{N}_u,\\
 \mat{B}_2&=\mat{b}_2\mat{N}_{u,\eta},\\
 \mat{B}_3(k)&=k\,\overline{\mat{B}}_3
 =k\,\overline{\mat{b}}_3\mat{N}_u,
 \end{aligned}
\end{equation}
where
\begin{align}
 \mat{b}_1&=\frac{1}{J_b}
 \begin{bmatrix}
 y_{b,\eta}&0&0\\
 0&-x_{b,\eta}&0\\
 0&0&0\\
 -x_{b,\eta}&y_{b,\eta}&0\\
 0&0&-x_{b,\eta}\\
 0&0&y_{b,\eta}
 \end{bmatrix},
 &
 \mat{b}_2&=\frac{1}{J_b}
 \begin{bmatrix}
 -y_b&0&0\\
 0&x_b&0\\
 0&0&0\\
 x_b&-y_b&0\\
 0&0&x_b\\
 0&0&-y_b
 \end{bmatrix},
 \\
 \overline{\mat{b}}_3&=-\ii
 \begin{bmatrix}
 0&0&0\\
 0&0&0\\
 0&0&1\\
 0&0&0\\
 0&1&0\\
 1&0&0
 \end{bmatrix}.
 \label{eq:b3_unit}
\end{align}
Equation~\eqref{eq:b3_unit} fixes the longitudinal sign inherited from the Fourier representation of longitudinal differentiation by $-\ii k$.

Introducing the unit-wavenumber block $\overline{\mat{B}}_3$ makes the spectral dependence explicit.  With $\Gamma_e$ denoting the element boundary and $\dd\Gamma=J_b\,\dd\eta$, define
\begin{align}
 \mat{E}_0&=\int_{\Gamma_e}\mat{B}_1^{\Hh}\mat{D}\mat{B}_1\,\dd\Gamma,
 &
 \mat{E}_1&=\int_{\Gamma_e}\mat{B}_2^{\Hh}\mat{D}\mat{B}_1\,\dd\Gamma,
 \nonumber\\
 \mat{E}_2&=\int_{\Gamma_e}\mat{B}_2^{\Hh}\mat{D}\mat{B}_2\,\dd\Gamma,
 &
 \mat{G}_3&=\int_{\Gamma_e}\overline{\mat{B}}_3^{\Hh}
 \mat{D}\mat{B}_1\,\dd\Gamma,
 \nonumber\\
 \mat{G}_4&=\int_{\Gamma_e}\overline{\mat{B}}_3^{\Hh}
 \mat{D}\mat{B}_2\,\dd\Gamma,
 &
 \mat{G}_5&=\int_{\Gamma_e}\overline{\mat{B}}_3^{\Hh}
 \mat{D}\overline{\mat{B}}_3\,\dd\Gamma,
 \nonumber\\
 \mat{M}_0&=\int_{\Gamma_e}\varrho\,
 \mat{N}_u^{\Hh}\mat{N}_u\,\dd\Gamma .
 \label{eq:unit_wavenumber_coefficients}
\end{align}
All seven matrices in \eqref{eq:unit_wavenumber_coefficients} are $3n_e\times3n_e$ operators in the element-local physical B\'ezier coordinates defined above. For fixed geometry, trace space and the stated frequency-independent material class,
\begin{equation}
 \begin{aligned}
 \mat{E}_3(k)&=k\mat{G}_3,\\
 \mat{E}_4(k)&=k\mat{G}_4,\\
 \mat{E}_5(k)&=k^2\mat{G}_5,
 \end{aligned}
 \label{eq:k_scaling}
\end{equation}
whereas $\mat{E}_0,\mat{E}_1,\mat{E}_2$ and $\mat{M}_0$ are independent of $k$ and $\Omega$.  The conjugate transpose in \eqref{eq:unit_wavenumber_coefficients}, combined with the purely imaginary $\overline{\mat{B}}_3$ and complex-symmetric $\mat{D}$, leads to complementary mixed terms involving $-\mat{G}_3^{\T}$ and $-\mat{G}_4^{\T}$.  Replacing the algebraic transposes in the operator equations by Hermitian transposes would therefore define a different model.

This grading has a direct physical origin: one longitudinal derivative paired with a radial or tangential derivative produces the two mixed, first-order wavenumber coefficients, two longitudinal derivatives produce the second-order coefficient, and the second time derivative enters only through the frequency-quadratic mass term.

Rational traces preserve this grading. For a fixed NURBS-compatible trace, $\bs{R}$, $\bs{R}_{,\eta}$, $\mat{C}_f$, $J_b$ and the geometric derivative blocks depend on $\eta$ but not on $k$ or $\Omega$, and the wavenumber dependence is confined to $\mat{B}_3=k\overline{\mat{B}}_3$; rational weights and curved geometry therefore change only the entries and quadrature requirements of the seven matrices, not the powers in \eqref{eq:k_scaling}.  For fixed control points and weights, $W(\eta)\ne0$, $J_b>0$, longitudinally and radially invariant element data, and frequency-independent $\mat{D}$ and $\varrho$, the seven matrices form the fixed-coefficient family used in the spectral-path reduction.

\subsection{Physical bounded and exterior trace operators}

Assume independent element-local trace coordinates, positive density and nonsingular $\mat E_0$. A sufficient constitutive class has a uniformly coercive Hermitian part, $\operatorname{Re}(\bs v^{\Hh}\mat D\bs v)\geq c\,\bs v^{\Hh}\bs v$ for some $c>0$ and every strain vector $\bs v$, together with $J_b>0$ and positive boundary quadrature preserving the rank of the radial strain block. The complex symmetry of $\mat D$ gives the stated transpose relations. The local radial equilibrium is source-free, with prescribed loading applied through the assembled boundary traces.

The radial solution of a bounded S-element is condensed to $\mat{K}\in\mathbb{C}^{3n_e\times3n_e}$ in the same element-local physical B\'ezier coordinates. It maps the local displacement coefficients $\bs{u}_\xi$ to their work-conjugate nodal-force vector $\bs{q}\in\mathbb{C}^{3n_e}$. The radial nodal force is defined by
\begin{equation}
 \bs{q}
 =\mat{E}_0\,\xi\bs{u}_{\xi,\xi}
 +\mat{E}_1^{\T}\bs{u}_\xi
 -\xi k\mat{G}_3^{\T}\bs{u}_\xi
 =\mat{K}(\xi,\Omega,k)\bs{u}_\xi .
 \label{eq:bounded_force_relation}
\end{equation}
Thus $\mat{K}$ is the physical bounded dynamic stiffness, used directly throughout. Following the scaled-boundary dynamic-stiffness construction \citep{SongWolf1997_SBFEMElastodynamics}, eliminating $\bs{u}_{\xi,\xi}$ from the radial equilibrium equation yields the present 2.5D Riccati equation:
\begin{align}
 \xi\mat{K}_{,\xi}
 ={}&-\bigl(\mat{K}-\mat{E}_1-\xi k\mat{G}_3\bigr)
 \mat{E}_0^{-1}
 \bigl(\mat{K}-\mat{E}_1^{\T}+\xi k\mat{G}_3^{\T}\bigr)
 \nonumber\\
 &+\mat{E}_2+\xi k(\mat{G}_4-\mat{G}_4^{\T})
 +\xi^2k^2\mat{G}_5-\Omega^2\xi^2\mat{M}_0.
 \label{eq:bounded_K_riccati}
\end{align}
Equation~\eqref{eq:bounded_K_riccati} retains the classical first-order nonlinear scaled-boundary dynamic-stiffness Riccati structure. The 2.5D dependence enters through the mixed terms proportional to $\xi k$, the longitudinal term proportional to $\xi^2k^2$ and the inertial term proportional to $\xi^2\Omega^2$; this matching of radial powers with spectral orders is the structure used by both exact reductions.
At $\xi=1$ and $k=0$, radial similarity gives
\[
 \Omega\mat K_{,\Omega}
 =-(\mat K-\mat E_1)\mat E_0^{-1}(\mat K-\mat E_1^{\T})
  +\mat E_2-\Omega^2\mat M_0,
 \qquad \mat K=\mat K(1,\Omega,0).
\]
This is the classical two-dimensional frequency dynamic-stiffness equation
\citep[Eq.~(7), $s=2$]{Song2009_SBFEMStructuralDynamics}. The joint two-parameter transport, characteristic closure and complete seven-coefficient covariance developed below extend this operator setting.

Centre admissibility requires bounded displacement and finite cross-sectional strain energy as $\xi\to0$, using a fixed nonnegative quadratic strain-energy density; the coercive Hermitian part of $\mat D$ above supplies such a form. Rigid translations are retained; divergent modes and logarithmic partners violating these conditions are excluded. Let $n=3n_e$ and let $\mathcal A(\Omega,k)$ contain all homogeneous displacement--force solutions satisfying these centre conditions, understood locally near the centre. Assume that this full admissible solution space is $n$-dimensional. Its nonsingular displacement-to-force graph defines the regular branch.

The graph $\mat K_0$ of the centre-admissible static space $\mathcal A(0,0)$ satisfies
\begin{equation}
 (\mat{E}_1-\mat{K}_0)\mat{E}_0^{-1}
 (\mat{K}_0-\mat{E}_1^{\T})+\mat{E}_2=\mat{0}.
 \label{eq:static_K0}
\end{equation}
For the convention $\bs d=\bs\phi\,\xi^\lambda$, the static quadratic eigenproblem is
\[
 [\lambda^2\mat E_0+\lambda(\mat E_1^{\T}-\mat E_1)-\mat E_2]\bs\phi=\bs0.
\]
If $\mat\Phi$ is a complete $n\times n$ displacement block of admissible modes, is nonsingular, and $\mat\Lambda$ is their diagonal exponent matrix, then
\begin{equation}
 \mat{K}_0=
 (\mat{E}_0\mat{\Phi}\mat{\Lambda}
  +\mat{E}_1^{\T}\mat{\Phi})\mat{\Phi}^{-1}.
\end{equation}
The zero-exponent rigid modes are included according to centre admissibility. When generalized modes are needed, the modal expression is replaced by $\mat K_0=\mat Q_0\mat P_0^{-1}$ for a complete admissible static subspace with nonsingular displacement block $\mat P_0$.

At finite $(\Omega,k)$, write a basis of the centre-admissible space $\mathcal A(\Omega,k)$ as $[\mat P^{\T},\mat Q^{\T}]^{\T}$, with displacement and force blocks $\mat P,\mat Q\in\mathbb C^{n\times n}$. Define a common graph domain $\mathcal D$ of positive-radius spectral states on which this subspace exists, depends continuously differentiably on $(\xi,\Omega,k)$, and $\det\mat P\ne0$. On $\mathcal D$, $\mat K=\mat Q\mat P^{-1}$ obeys \eqref{eq:bounded_K_riccati}. All queries and their transformed arguments below are restricted to this domain. Each Riccati continuation uses a connected pole-free interval; loss of displacement-block rank can produce a graph pole even while the full subspace remains regular. Static initialization further assumes $\mat K\to\mat K_0$ and $\xi\mat K_{,\xi}\to\mat0$ at the centre. The physical element stiffness is $\mat{K}(1,\Omega,k)$ wherever this boundary graph exists.

\paragraph{Interior physical-field recovery}
Let $\bs d(\xi):=\bs u_\xi$ and $\bs d_b:=\bs d(1)=\bs b_e$, retaining the element-local physical B\'ezier coordinates for interior recovery.
The force relation \eqref{eq:bounded_force_relation} gives
\begin{equation}
 \xi\bs d_{,\xi}=\mat A\bs d,\qquad
 \mat A=\mat E_0^{-1}
 [\mat K-\mat E_1^{\T}+\xi k\mat G_3^{\T}].
 \label{eq:interior_generator}
\end{equation}
For fixed $(\Omega,k)$, let $\mat T_u(\xi_2,\xi_1)$ propagate
the regular radial displacement between two positive radii in one covered
pole-free graph interval. The source displacement block is nonsingular,
and endpoint bases refer to the same solution coefficients. At a physical
point $(\xi,\eta)$ with $\xi>0$, the displacement, engineering strain and ordinary
stress vectors are recovered from the same boundary trace:
\begin{equation}
 \begin{aligned}
 \widetilde{\bs u}&=\mat R_u\bs d_b,
 &\mat R_u&=\mat N_u\mat T_u(\xi,1),\\
 \widetilde{\bs\varepsilon}&=\mat R_\varepsilon\bs d_b,
 &\mat R_\varepsilon&=\mat C_\varepsilon\mat T_u(\xi,1),\\
 \widetilde{\bs\sigma}&=\mat R_\sigma\bs d_b,
 &\mat R_\sigma&=\mat D\mat C_\varepsilon\mat T_u(\xi,1),
 \end{aligned}
 \label{eq:interior_recovery}
\end{equation}
where
\begin{equation}
 \mat C_\varepsilon=\xi^{-1}
 [\mat B_1\mat A+\mat B_2+\xi k\overline{\mat B}_3].
 \label{eq:interior_strain_map}
\end{equation}
The physical traction is
$\widetilde{\bs t}=\widetilde{\boldsymbol\sigma}^{\mathrm{ten}}\bs n$,
where $\bs n$ is a physical unit normal and
$\widetilde{\boldsymbol\sigma}^{\mathrm{ten}}$ is the symmetric tensor
formed from the six ordinary stress components.

An exterior scaled-boundary subdomain uses an outward radial coordinate.  The semi-infinite outgoing field is condensed to the physical assembly impedance $\mat{S}_\infty$, which maps interface displacement to the exterior subdomain force.  Its governing Riccati equation has a different sign structure and is written explicitly in \cref{subsec:realization}. Both $\mat{K}$ and $\mat{S}_\infty$ are expressed on their physical traces, enabling additive global equilibrium after the exterior trace has been scattered to the bounded-domain degrees of freedom.

\FloatBarrier
\section{Exact spectral-path reduction}
\label{sec:spectral_path}

This section develops the first equivalence structure in radial--spectral parameter space.  A joint rescaling of the radial coordinate, frequency and longitudinal wavenumber leaves the graph of the full centre-admissible solution space invariant.  The resulting invariant representation and transport identity determine which prescribed spectral paths are characteristics of the operator equation.

\subsection{Radial--spectral similarity}

Consider fixed geometry and trace data, with frequency-independent constitutive and inertial coefficients satisfying \eqref{eq:k_scaling}. The regular branch is the graph of the full centre-admissible space $\mathcal A(\Omega,k)$ on $\mathcal D$, under the existence, dimension and graph assumptions of Section~2.3. Its rescaling invariance follows from the homogeneous radial system and the centre conditions. For $s>0$, define the scaled variables by
\begin{equation}
 \xi_s=s\xi,\qquad \Omega_s=s^{-1}\Omega,\qquad k_s=s^{-1}k.
 \label{eq:spectral_scaling_action}
\end{equation}
This radial--spectral transformation is denoted by $\mathcal{S}_s$. The products
\[
 \chi=\xi\Omega,\qquad \psi=\xi k,
\]
are invariant under \eqref{eq:spectral_scaling_action}.

The force relation and homogeneous radial equilibrium give the original displacement--force system
\[
 \begin{aligned}
  \xi\bs d_{,\xi}&=\mat E_0^{-1}
  [\bs q-(\mat E_1^{\T}-\psi\mat G_3^{\T})\bs d],\\
  \xi\bs q_{,\xi}&=(\mat E_1+\psi\mat G_3)\xi\bs d_{,\xi}\\
  &\quad+[\mat E_2+\psi(\mat G_4-\mat G_4^{\T})
   +\psi^2\mat G_5-\chi^2\mat M_0]\bs d.
 \end{aligned}
\]
Its coefficients depend only on $\chi$ and $\psi$. Hence $\bs d_s(\xi)=\bs d(s\xi;\Omega/s,k/s)$ and $\bs q_s(\xi)=\bs q(s\xi;\Omega/s,k/s)$ solve the same system at $(\Omega,k)$ on the corresponding positive-radius interval. The strain representation gives $\widetilde{\bs\varepsilon}_s(\xi,\eta)=s\widetilde{\bs\varepsilon}(s\xi,\eta;\Omega/s,k/s)$. With area element $\xi\,\dd\xi\,\dd\Gamma$, substitution $r=s\xi$ therefore yields $\mathcal E_a[\bs d_s]=\mathcal E_{sa}[\bs d]$, where $\mathcal E_a$ denotes the cross-sectional strain energy in $0<\xi<a$ at the respective spectral parameters. Bounded displacement and finite centre energy are preserved. The inverse correspondence uses $1/s$, so rescaling maps the full admissible space at $(\Omega/s,k/s)$ onto $\mathcal A(\Omega,k)$. Their displacement--force subspaces at corresponding radii are consequently equal, and their graphs agree wherever the displacement blocks are nonsingular:
\begin{equation}
 \mat{K}(s\xi,s^{-1}\Omega,s^{-1}k)
 =\mat{K}(\xi,\Omega,k),
 \qquad s>0.
 \label{eq:selected_branch_invariance}
\end{equation}
This identity holds when both states lie in the common graph domain $\mathcal D$. Choosing $s=1/\xi$ gives the similarity representation
\begin{equation}
 \mat{K}(\xi,\Omega,k)
 =\widehat{\mat{K}}(\xi\Omega,\xi k)
 =\widehat{\mat{K}}(\chi,\psi),
 \label{eq:spectral_homogeneity}
\end{equation}
whenever the corresponding boundary query lies in $\mathcal D$. For fixed $\Omega\ne0$ and $k$, reparameterize a radial solution as $\bs u(\chi)=\bs u_\xi(\chi/\Omega;\Omega,k)$. The force relation becomes $\bs q=\mat E_0\chi\,\dd\bs u/\dd\chi+\mat E_1^{\T}\bs u-\psi\mat G_3^{\T}\bs u$, where the derivative follows the radial line $\psi/\chi=k/\Omega$ at fixed spectral parameters. Thus displacement and force acquire the same right normalization under rescaling, and their graph $\mat K$ has zero similarity exponent.

On the $C^1$ graph domain $\mathcal D$, differentiating \eqref{eq:selected_branch_invariance} with respect to $s$ at $s=1$ gives the transport identity
\begin{equation}
 \xi\mat{K}_{,\xi}
 =\Omega\mat{K}_{,\Omega}+k\mat{K}_{,k}.
 \label{eq:homogeneity_identity}
\end{equation}
Here differentiation of the transformed arguments produces $\xi\partial_\xi-\Omega\partial_\Omega-k\partial_k$. The representation \eqref{eq:spectral_homogeneity} reduces the joint dependence on $(\xi,\Omega,k)$ to $(\chi,\psi)$; its restriction to a one-dimensional spectral path is addressed next.

\subsection{Characteristic-path closure}

Now consider a $C^1$ spectral path $k=k(\Omega)$ at fixed $\xi$, on a connected interval $I$ with $\Omega\ne0$ and $(\xi,\Omega,k(\Omega))\in\mathcal D$. The total derivative along the path is
\begin{equation}
 \frac{\dd\mat{K}}{\dd\Omega}
 =\mat{K}_{,\Omega}+k'(\Omega)\mat{K}_{,k}.
 \label{eq:path_total_derivative}
\end{equation}
Combining \eqref{eq:path_total_derivative} with the transport identity \eqref{eq:homogeneity_identity} gives the exact path residual
\begin{equation}
 \Omega\frac{\dd\mat{K}}{\dd\Omega}
 -\xi\mat{K}_{,\xi}
 =\bigl[\Omega k'(\Omega)-k(\Omega)\bigr]\mat{K}_{,k}.
 \label{eq:path_identity}
\end{equation}
The scalar factor is the characteristic path residual
\[
 \beta(\Omega)=\Omega k'(\Omega)-k(\Omega),
\]
and the transverse residual operator is
\begin{equation}
 \mathcal{R}_{\mathrm{path}}=\beta(\Omega)\,\mat{K}_{,k}.
 \label{eq:path_residual_operator}
\end{equation}

For the selected centre-regular branch, the path admits exact one-dimensional closure,
\begin{equation}
 \Omega\frac{\dd\mat{K}}{\dd\Omega}
 =\xi\mat{K}_{,\xi},
 \label{eq:exact_closure}
\end{equation}
if and only if $\beta(\Omega)\mat{K}_{,k}=\mat{0}$ at every point of $I$. This follows directly from \eqref{eq:path_identity}. For full-operator closure, assume $\mat K_{,k}\ne\mat0$ on a dense subset of $I$; in particular it may vanish at isolated states. Since $\beta$ is continuous, closure then requires throughout $I$
\begin{equation}
 \Omega k'(\Omega)=k(\Omega),
 \label{eq:path_condition}
\end{equation}
Writing $k(\Omega)=\Omega g(\Omega)$ gives $\Omega k'-k=\Omega^2g'$, so $g\equiv\rho$ is constant on the connected nonzero-frequency interval. Under the stated nondegeneracy assumption, the compatible paths are precisely the constant signed-slowness rays
\begin{equation}
 k=\rho\Omega,
 \qquad \rho=\text{constant},
 \label{eq:characteristic_rays}
\end{equation}
including the zero ray $\rho=0$. Conversely, $k=\rho\Omega$ gives $\beta=0$, so the condition is also sufficient.

\begin{figure}[!htbp]
\centering
\captionsetup{font=footnotesize,skip=5pt}
\begin{minipage}{0.78\linewidth}
\centering
\captionsetup[subfigure]{font=theorylabel,skip=3pt,justification=centering}
\begin{subfigure}[t]{0.485\linewidth}
\centering\includegraphics[width=\linewidth]{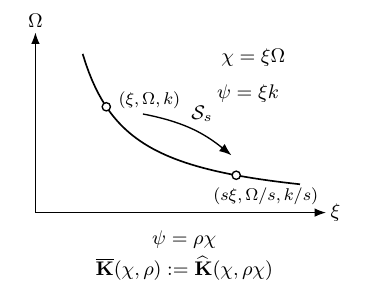}
\caption{Similarity and ray restriction.}
\end{subfigure}\hfill
\begin{subfigure}[t]{0.485\linewidth}
\centering\includegraphics[width=\linewidth]{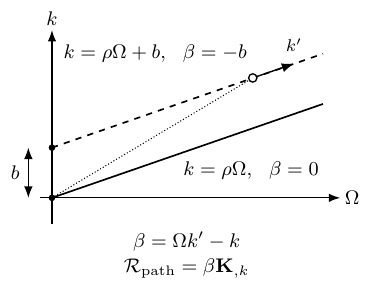}
\caption{A ray and a shifted path.}
\end{subfigure}
\end{minipage}
\hypersetup{linkcolor=black,citecolor=black}
\caption{Geometry of characteristic reuse for the selected centre-regular branch. (a) Rescaling $\mathcal S_s\colon(\xi,\Omega,k)\mapsto(s\xi,\Omega/s,k/s)$ preserves $(\chi,\psi)$ and the dynamic stiffness. Restriction to a fixed signed ray defines $\overline{\mat K}(\chi,\rho)=\widehat{\mat K}(\chi,\rho\chi)$. (b) A solid ray through the spectral origin has $\beta=\Omega k'-k=0$; the dashed shifted path has nonzero intercept $b$ and $\beta=-b$. At the marked state, the dotted origin direction differs from the tangent $k'$. Exact closure requires $\beta\mat K_{,k}=\mat0$ in \eqref{eq:path_identity}; a shifted path generally retains the transverse residual, with degenerate $k$-independent cases still allowed. The positive-slope sketch illustrates a criterion valid for both signs of $\rho$; axes are uncalibrated.}
\label{fig:theory_path}
\end{figure}

\Cref{fig:theory_path} connects the radial--spectral invariants to this closure criterion. Here $\overline{\mat K}(\chi,\rho):=\widehat{\mat K}(\chi,\rho\chi)$ restricts the two-invariant family to a fixed signed ray; $\rho$ labels the resulting one-parameter trajectories.

For a steady load $\bs p(x,y,z,t)=\bs p_0(x,y,z-vt)$ with fixed footprint and amplitude and nonzero constant signed speed $v$, the double Fourier transform has the form $2\pi\delta(\Omega-vk)\widehat{\bs p}_0(x,y;k)$, where $\widehat{\bs p}_0$ is the spatial transform with kernel $\e^{\ii kz}$. Its support selects precisely one compatible ray,
\begin{equation}
 k=\rho\Omega,
 \qquad
 \rho=\frac{k}{\Omega}=\frac{1}{v}.
 \label{eq:moving_load_ray}
\end{equation}
This steady translating-load assumption supplies the ray independently of the operator analysis. The physical spectral path therefore coincides with an \emph{exact characteristic trajectory of the operator} on its graph domain. An additional time envelope $h(t)$ replaces the delta factor by $\widehat h(\Omega-vk)$ and generally requires more than this ray.  Since $\psi=\rho\chi$, \eqref{eq:spectral_homogeneity} reduces to
\begin{equation}
 \mat{K}(\xi,\Omega,\rho\Omega)
 =\overline{\mat{K}}(\chi,\rho),
 \qquad \chi=\xi\Omega.
 \label{eq:fixed_ray_operator}
\end{equation}
The result holds for polynomial and rational traces alike, since rational weights and curved geometry alter the seven matrices but introduce no additional spectral scale.

On a fixed signed $\rho$ and for $\chi>0$, choose a fixed positive reference frequency $\chi_{\mathrm{ref}}$ and let $\tau=\log(\chi/\chi_{\mathrm{ref}})$. Logarithms of $\chi$ below use this reference scale. Since $\dd/\dd\tau=\chi\,\dd/\dd\chi$, the physical bounded equation becomes
\begin{align}
 \frac{\dd\overline{\mat{K}}}{\dd\tau}
 ={}&-\bigl(\overline{\mat{K}}-\mat{E}_1-
 \chi\rho\mat{G}_3\bigr)\mat{E}_0^{-1}
 \bigl(\overline{\mat{K}}-\mat{E}_1^{\T}+
 \chi\rho\mat{G}_3^{\T}\bigr)
 \nonumber\\
 &+\mat{E}_2+\chi\rho(\mat{G}_4-\mat{G}_4^{\T})
 +\chi^2\rho^2\mat{G}_5-\chi^2\mat{M}_0.
 \label{eq:bounded_ray_riccati}
\end{align}
For a selected branch admitting a regular expansion $\overline{\mat K}=\mat K_0+\chi\mat K_1+\chi^2\mat K_2+O(\chi^3)$ at fixed $\rho$, define $\mat L_0=(\mat K_0-\mat E_1)\mat E_0^{-1}$ and $\mat R_0=\mat E_0^{-1}(\mat K_0-\mat E_1^{\T})$. Coefficient matching in \eqref{eq:bounded_ray_riccati} gives
\[
 \begin{aligned}
 \mat K_1+\mat L_0\mat K_1+\mat K_1\mat R_0
 &=\rho[\mat G_3\mat R_0-\mat L_0\mat G_3^{\T}+\mat G_4-\mat G_4^{\T}],\\
 2\mat K_2+\mat L_0\mat K_2+\mat K_2\mat R_0
 &=\rho^2\mat G_5-\mat M_0
 -(\mat K_1-\rho\mat G_3)\mat E_0^{-1}(\mat K_1+\rho\mat G_3^{\T}).
 \end{aligned}
\]
Unique startup coefficients require invertibility of $\mat X\mapsto m\mat X+\mat L_0\mat X+\mat X\mat R_0$ for $m=1,2$, equivalently $m+\lambda_i(\mat L_0)+\lambda_j(\mat R_0)\ne0$ for every eigenvalue pair. The moment construction uses this regular expansion of the selected graph.

The numerical start is the truncation $\mat K_{\mathrm{start}}=\mat K_0+\chi_0\mat K_1+\chi_0^2\mat K_2$ at $\chi_0>0$, with an $O(\chi_0^3)$ startup remainder under this expansion. At $\xi=1$, $\chi=\Omega$, so the exact query is $\overline{\mat K}(\Omega_j,\rho)$; computed queries also incur finite solver-tolerance and dense-output interpolation errors.

The same characteristic closure extends to the displacement generator in
\eqref{eq:interior_generator}: along $k=\rho\Omega$, it depends on
$\chi=\xi\Omega$ and the fixed signed $\rho$. Let
$\mat\Phi(\chi,\rho)$ be the displacement block of a fundamental basis
of the same regular solution subspace, using a common right gauge.
Propagation
using \eqref{eq:interior_generator} requires the entire endpoint interval
to lie in a covered pole-free graph chart, so both endpoint blocks are
nonsingular in this realization. Then
\begin{equation}
 \mat T_u(\xi_2,\xi_1;\Omega,\rho)
 =\mat\Phi(\xi_2\Omega,\rho)
  \mat\Phi(\xi_1\Omega,\rho)^{-1}.
 \label{eq:characteristic_field_transfer}
\end{equation}
The common gauge cancels in this ratio; independently re-gauged endpoint
bases require their recorded connection. One characteristic transfer
trajectory supports interior displacement, strain and stress queries
whose positive endpoints $\xi_1\Omega,\xi_2\Omega$ and intervening graph
interval are covered. Numerically, the regular displacement--force subspace is propagated in the logarithmic characteristic coordinate with joint QR re-orthonormalization of both blocks, and a local displacement-block solve evaluates the transfer in \eqref{eq:characteristic_field_transfer}.

Several axles travelling at the same signed speed share the same $\rho$ and therefore the same bounded and exterior operator trajectories.  Axle loads, transverse positions, longitudinal lags and footprint widths modify the right-hand side but not the local trajectory count. Distinct speed magnitudes generally require separate characteristic trajectories; opposite signs at the same magnitude permit the reciprocal operator reuse described below.

\subsection{Scope and limiting cases}

The necessity of \eqref{eq:path_condition} uses the full-operator nondegeneracy assumption above. On an interval where $\mat K_{,k}=\mat 0$, closure is governed by the product criterion $\beta\mat K_{,k}=\mat 0$, so an operator independent of $k$ on a spectral region admits any path remaining in that region; isolated zeros preserve ray necessity when nonzero-derivative states are dense. Closure of one projected load or observation response does not by itself establish closure of the full operator. For a constant frequency offset $\Omega_0$ and nonzero signed speed $v$, the shifted path $k=(\Omega-\Omega_0)/v$ has $\beta=\Omega_0/v$, so its transverse residual is $\mathcal{R}_{\mathrm{path}}=(\Omega_0/v)\mat K_{,k}$ and closure on a nondegenerate interval requires $\Omega_0=0$. Reverse motion changes the signed $\rho$ and the odd-wavenumber terms $\mat G_3,\mat G_4$; reciprocal branches supply the corresponding operators from the opposite-sign trajectory.

For real trace geometry and $\mat D^{\T}=\mat D$, the matrices $\mat E_0,\mat E_2,\mat G_5,\mat M_0$ are algebraically symmetric. Transposing the complete bounded and exterior Riccati equations reverses $k$, including both mixed terms. The original systems conserve the Green concomitant $\bs d_-^{\T}\bs q_+-\bs q_-^{\T}\bs d_+$. It vanishes at the centre for bounded displacement with the coercive finite-energy condition of Section~2.3, and at infinity for decaying regularizations with identical complex-symmetric material data at both wave-number signs. On common nonsingular graph domains, taking the radiation limit gives
\[
 \overline{\mat K}(\chi,-\rho)=\overline{\mat K}(\chi,\rho)^{\T},
 \qquad
 \mat S_\infty(\chi,-\rho)=\mat S_\infty(\chi,\rho)^{\T}.
\]
Thus either signed trajectory supplies both operators by algebraic transpose, with signed load and observation phases retained in reconstruction. This reciprocity uses the same geometry and material distribution; the canonical maps of Section~\ref{sec:covariance} relate bounded coefficient families.

The zero ray $\rho=0$ is compatible, but the physical operator is generally poorly conditioned as $\Omega\rightarrow0$ along it. The zero-frequency endpoint is treated separately in \cref{subsec:realization}. The exterior impedance $\mat{S}_\infty$ is an independently initialized outgoing trajectory on the same signed ray, so the spectral reduction applies to it unchanged, although it lies outside the bounded local covariance classes.

The similarity and transport identities are exact for the fixed seven-coefficient family of Section~\ref{sec:formulation} and the centre-admissible solution graph on the common nonsingular domain $\mathcal D$. Frequency-dependent material data can retain the powers $k\mat G_3(\Omega)$, $k\mat G_4(\Omega)$ and $k^2\mat G_5(\Omega)$; the joint radial--spectral identities above use their frequency independence.

\FloatBarrier
\section{Exact covariance of local dynamic-stiffness operator families}
\label{sec:covariance}

The second equivalence structure acts in local-operator space.  A graded transformation of the complete coefficient tuple intertwines the nonlinear dynamic-stiffness flow and therefore induces an exact covariance over the entire two-parameter family.  This action is independent of the radial--spectral action of \cref{sec:spectral_path}.  We first establish the full covariance and then compose the two actions on a characteristic trajectory.

\subsection{Covariant local operator classes}

The local equivalence object is the complete seven-coefficient tuple. For each bounded S-element $e$, define the local operator tuple
\begin{equation}
 \mathcal{O}_e=
 \bigl(\mat{E}_{0,e},\mat{E}_{1,e},\mat{E}_{2,e},
 \mat{G}_{3,e},\mat{G}_{4,e},\mat{G}_{5,e},\mat{M}_{0,e};
 \mathcal{M}_e\bigr),
\end{equation}
where $\mathcal{M}_e$ contains the material identity, trace degree, topology, trace dimension and orientation convention and, for classified rational traces, the compatible weight, parameterization and extraction metadata. Membership in a covariance class is determined by the coefficient relations below.

Let $\mat V\in\mathbb R^{n\times n}$, $n=3n_e$, be a nonsingular map between equal-dimensional local trace spaces, and let $a>0$ be a dimensionless grading scale. A geometric realization identifies $a$ with its uniform length ratio. The pair $(a,\mat V)$ is an \emph{admitted canonical map} from $\mathcal O_A$ to $\mathcal O_B$ when
\begin{align}
 \mat{E}_{j,B}&=\mat{V}\mat{E}_{j,A}\mat{V}^{\T},
 &&j=0,1,2,
 \nonumber\\
 \mat{G}_{j,B}&=a\mat{V}\mat{G}_{j,A}\mat{V}^{\T},
 &&j=3,4,
 \nonumber\\
 \mat{G}_{5,B}&=a^2\mat{V}\mat{G}_{5,A}\mat{V}^{\T},
 &
 \mat{M}_{0,B}&=a^2\mat{V}\mat{M}_{0,A}\mat{V}^{\T},
 \label{eq:canonical_coefficients}
\end{align}
and $\mathcal{M}_A,\mathcal{M}_B$ contain compatible material and trace data.

The admitted polynomial and rational-permutation subclasses use
\[
 \begin{aligned}
 \mat{Q}_3&=\operatorname{diag}(\mat{Q}_2,1),\\
 \mat{V}&=\mat{P}\otimes\mat{Q}_3,
 \end{aligned}
\]
where $\mat{P}$ restores the admitted trace correspondence and $\mat{Q}_2$ is an admissible orthogonal in-plane map.  The exponents $(0,0,0,1,1,2,2)$ in \eqref{eq:canonical_coefficients} follow geometrically from $J_b\sim a^2$, $\mat{B}_1,\mat{B}_2\sim a^{-1}$ and $\overline{\mat{B}}_3\sim a^0$.  They are also precisely the grading required for covariance under dilation of the spectral arguments to $(a\Omega,ak)$. Translation does not appear because the coefficient kernel uses boundary coordinates relative to the translated scaling centre.

These maps are closed under composition. Let $\mat X_j$ denote the $j$th matrix of the tuple and $d_j$ its scale degree in \eqref{eq:canonical_coefficients}, $(d_j)=(0,0,0,1,1,2,2)$. If $(a,\mat{V})$ relates $A$ to $B$ and $(b,\mat{W})$ relates $B$ to $C$, substituting the coefficient relations twice gives
\[
 \mat X_{j,C}
 =b^{d_j}\mat W\mat X_{j,B}\mat W^{\T}
 =(ab)^{d_j}(\mat W\mat V)\mat X_{j,A}(\mat W\mat V)^{\T},
\]
so the composed map is $(ab,\mat W\mat V)$. The identity $(1,\mat I)$ is admitted, and so is the inverse $(a^{-1},\mat V^{-1})$, because \eqref{eq:canonical_coefficients} can be solved for the $A$-quantities. These properties establish reflexivity, symmetry and transitivity for operators with compatible material and trace data. The resulting covariance classes consist of complete operator tuples connected by admitted maps.

The term \emph{canonical representative} denotes an arbitrary but fixed member chosen from a covariance class.  Replacing that member by another and composing the admitted maps leaves every statement below invariant, so a unique canonical normal form is unnecessary.

The composition algebra and covariance derivation admit any nonsingular $\mat V$ satisfying \eqref{eq:canonical_coefficients}; orthogonal component transformations characterize the geometric subclass used here. Compatibility of the trace and material data remains part of the class definition because these discrete data cannot be recovered from the coefficient matrices alone.

\subsection{Covariance of the dynamic-stiffness family}
\label{subsec:dynamic_covariance}

\emph{Canonical covariance.} Suppose $\mathcal O_A$ and $\mathcal O_B$ satisfy \eqref{eq:canonical_coefficients} for $(a,\mat V)$ and the full centre-admissible-space hypotheses of Section~2.3. With nonnegative Hermitian-part strain energy, or a uniformly equivalent energy form, the corresponding dynamic-stiffness graphs satisfy
\begin{equation}
 \mat{K}_B(\xi,\Omega,k)
 =\mat{V}\,
 \mat{K}_A(\xi,a\Omega,ak)\,
 \mat{V}^{\T}.
 \label{eq:canonical_full_covariance}
\end{equation}
\emph{Proof.} At paired spectra $(\Omega_A,k_A)=(a\Omega_B,ak_B)$, the dual state correspondence is
\[
 \bs d_B=\mat V^{-\T}\bs d_A,\qquad
 \bs q_B=\mat V\bs q_A,
 \qquad \bs q_B^{\T}\bs d_B=\bs q_A^{\T}\bs d_A.
\]
Substitution in the original displacement--force system of Section~3.1 intertwines both radial equations; the inverse uses $\mat V^{-1}$ and $a^{-1}$. Independent finite-dimensional traces make bounded displacement equivalent to bounded coefficients, which this constant invertible map preserves. Expanding the integrated strain form in $(\bs d_{,\xi},\xi^{-1}\bs d,k\bs d)$ and applying all seven relations gives
\[
 \mathcal E_{B,r}[\bs d_B;k_B]
 =\mathcal E_{A,r}[\bs d_A;ak_B],
 \qquad
 \mathcal E_{e,r}=\tfrac12\int_0^r\!\int_{\Gamma_e}
 \operatorname{Re}(\widetilde{\bs\varepsilon}_e^{\Hh}
 \mat D_e\widetilde{\bs\varepsilon}_e)\,\xi\,\dd\Gamma\,\dd\xi.
\]
The equality first holds on truncated centre annuli and preserves finite centre energy in the limit. Uniformly equivalent energy forms give the same admissibility. For an independently prescribed energy criterion, equivalence of its finiteness under the dual state map is an additional premise, separate from algebraic intertwining.

The full admissible solution spaces therefore correspond bijectively. Choosing mapped bases gives $\mat P_B=\mat V^{-\T}\mat P_A$ and $\mat Q_B=\mat V\mat Q_A$, hence \eqref{eq:canonical_full_covariance} wherever $(\xi,\Omega_B,k_B)\in\mathcal D_B$ and $(\xi,a\Omega_B,ak_B)\in\mathcal D_A$. At zero spectra the same correspondence preserves the admissible static space, its exponents and generalized modes, and yields $\mat K_{0,B}=\mat V\mat K_{0,A}\mat V^{\T}$. Substitution also verifies covariance of \eqref{eq:static_K0} and \eqref{eq:bounded_K_riccati}.

Restricting to $k=\rho\Omega$ and using \eqref{eq:fixed_ray_operator} on both sides gives the fixed-characteristic recovery relation
\begin{equation}
 \overline{\mat{K}}_B(\chi,\rho)
 =\mat{V}\,
 \overline{\mat{K}}_A(a\chi,\rho)\,
 \mat{V}^{\T}.
 \label{eq:canonical_recovery}
\end{equation}

Equation~\eqref{eq:canonical_full_covariance} shows that the covariance of the complete seven-coefficient tuple is inherited by the nonlinear solution family. Its consequence extends beyond reuse of individual stiffness or mass matrices: one canonical representative determines the dynamic stiffness of every admitted member throughout the common existence interval. Spectral argument dilation and congruence replace repeated independent evolution, with $\chi$ changed to $a\chi$ and no additional stiffness-amplitude factor.

The admitted rational-permutation subclass contains one affinely parameterized rational B\'ezier span per polygon edge. Degree, span topology, trace dimension, normalized weight pattern, parameterization signature and extraction signature agree under the same permutation $\mat{P}$. Control geometry and scaling centres are related by translation, an admitted orthogonal map and positive uniform scale.

On normalized affine spans, the parameter correspondence is $\eta_A=\phi(\eta_B)=\pm\eta_B$. If $\mat P_p$ reverses degree-$p$ indices and the weights and control points are reversed consistently, then
\[
 \bs R_B(\eta_B)=\bs R_A(-\eta_B)\mat P_p,\qquad
 \bs R_{B,\eta_B}(\eta_B)=-\bs R_{A,\eta_A}(-\eta_B)\mat P_p.
\]
The extraction row and column permutations use this same correspondence. Geometric reflection and restored boundary ordering satisfy $\det(\mat Q_2)\phi'=1$, giving $J_{b,B}=a^2J_{b,A}>0$. Since $\mat Q_3$ fixes the longitudinal axis, signed slowness is unchanged.

Trace metadata identify possible correspondences; class membership additionally requires all seven coefficient covariance relations in \eqref{eq:canonical_coefficients}. Altered-weight, material, parameterization and extraction controls are listed in \Cref{tab:canonical_controls}.

For isotropic materials, the stated geometric correspondence induces orthogonal in-plane covariance. A fixed anisotropic tensor requires a material symmetry; alternatively, geometry and constitutive orientation may co-transform. Radial material invariance retains the Section~2 assumptions; material interfaces remain conforming element boundaries, and each class retains its actual material data.

\paragraph{Physical-field covariance extension}
The dual amplitude correspondence $\bs d_A=\mat V^{\T}\bs d_B$ follows from the algebraic state map. Pointwise displacement, strain and stress require a stronger certificate. At paired normalized points $(\xi,\eta_A)$ and $(\xi,\eta_B)$, let $\eta_A=\phi(\eta_B)$ be a fixed differentiable span correspondence and require
\[
 \bs x_{\perp,B}-\bs x_{0,B}
 =a\mat Q_2(\bs x_{\perp,A}-\bs x_{0,A}),\qquad
 \mat Q=\operatorname{diag}(\mat Q_2,1),\qquad \mat Q^{\T}\mat Q=\mat I_3,
\]
where $\bs x_\perp$ and $\bs x_0$ are cross-sectional position and centre vectors. Boundary orientation is restored to keep $J_b>0$. The pointwise basis and strain-block identities are
\[
 \begin{aligned}
  \mat N_{u,B}\mat V^{-\T}&=\mat Q\mat N_{u,A},\\
  \mat B_{1,B}\mat V^{-\T}&=a^{-1}\mat T_\varepsilon\mat B_{1,A},\\
  \mat B_{2,B}\mat V^{-\T}&=a^{-1}\mat T_\varepsilon\mat B_{2,A},\\
  \overline{\mat B}_{3,B}\mat V^{-\T}
    &=\mat T_\varepsilon\overline{\mat B}_{3,A}.
 \end{aligned}
\]
Here $\mat N_u\in\mathbb R^{3\times n}$, the strain blocks are $6\times n$, and the derivative in $\mat B_{2,B}$ includes the chain factor $\phi'$. These identities apply to any real nonsingular trace map satisfying them.

Define $\mat T_\sigma\in\mathbb R^{6\times6}$ by the active tensor map $\mat S_B=\mat Q\mat S_A\mat Q^{\T}$, listed in ordinary-component order $[xx,yy,zz,xy,yz,zx]$. Engineering strain uses the Section~2.2 convention. Tensor contraction invariance gives
\[
 \mat J=\operatorname{diag}(1,1,1,2,2,2),\qquad
 \mat T_\varepsilon=\mat J\mat T_\sigma\mat J^{-1},\qquad
 \mat T_\sigma^{\T}\mat T_\varepsilon=\mat I_6.
\]
These identities hold for rotations and reflections. Constitutive covariance at the paired points is $\mat D_B=\mat T_\sigma\mat D_A\mat T_\varepsilon^{-1}$. Together with the seven-matrix certificate, the geometry and pointwise identities constitute a sufficient physical-field certificate.

At paired spectra $(\Omega_A,k_A)=(a\Omega_B,ak_B)$, \eqref{eq:interior_generator} and \eqref{eq:canonical_full_covariance} give
\[
 \mat A_B=\mat V^{-\T}\mat A_A\mat V^{\T},\qquad
 \mat T_{u,B}(\xi_2,\xi_1)
 =\mat V^{-\T}\mat T_{u,A}(\xi_2,\xi_1)\mat V^{\T}.
\]
The transfers use compatible endpoint bases, nonsingular source blocks and a covered common graph interval as in Section~3. The pointwise certificate yields $\mat C_{\varepsilon,B}\mat V^{-\T}=a^{-1}\mat T_\varepsilon\mat C_{\varepsilon,A}$; the longitudinal term carries this same inverse-length factor because $k_A=ak_B$. Multiplying by the transfer and constitutive maps proves the composed field recovery
\begin{equation}
 \begin{aligned}
 \mat R_{u,e}(\Omega,\rho)
   &=\mat Q_e\mat R_{u,c(e)}(a_e\Omega,\rho)\mat V_e^{\T},\\
 \mat R_{\varepsilon,e}(\Omega,\rho)
   &=a_e^{-1}\mat T_\varepsilon(\mat Q_e)
     \mat R_{\varepsilon,c(e)}(a_e\Omega,\rho)\mat V_e^{\T},\\
 \mat R_{\sigma,e}(\Omega,\rho)
   &=a_e^{-1}\mat T_\sigma(\mat Q_e)
     \mat R_{\sigma,c(e)}(a_e\Omega,\rho)\mat V_e^{\T}.
 \end{aligned}
 \label{eq:composed_field_recovery}
\end{equation}
The point arguments are suppressed; representative recovery uses the certified corresponding point and both scaled transfer endpoints. Each member uses its own globally solved boundary amplitude; the representative field is evaluated with $\bs d_{b,A}=\mat V^{\T}\bs d_{b,B}$. Equality of independently loaded global-model responses additionally requires corresponding loads and assembly. Physical traction has the factor $a^{-1}$ with $\bs n_B=\mat Q\bs n_A$. Physical-field classes additionally satisfy the pointwise geometric, basis and constitutive certificate and are tracked separately from operator classes.

\subsection{Representative trajectories and composed recovery}

Let $c(e)$ denote the index of the canonical representative assigned to bounded element $e$, and let $(a_e,\mat{V}_e)$ be its admitted canonical map from that representative. At the physical boundary $\xi=1$, write $\mat{K}_e(\Omega,\rho):=\mat{K}_e(1,\Omega,\rho\Omega)$. The two independent exact reductions then compose.

Under the hypotheses above, restricting \eqref{eq:canonical_full_covariance} to the characteristic path \eqref{eq:characteristic_rays} and setting $\xi=1$ gives
\begin{equation}
 \mat{K}_e(\Omega,\rho)
 =\mat{V}_e\,
 \overline{\mat{K}}_{c(e)}(a_e\Omega,\rho)\,
 \mat{V}_e^{\T}.
 \label{eq:composed_recovery}
\end{equation}
Indeed, \eqref{eq:canonical_recovery} applies to the admitted pair $(c(e),e)$ with the canonical representative as $A$, and the characteristic restriction composes with the member transformation.

Equation~\eqref{eq:composed_recovery} is the central relation of the framework. For each signed slowness, all requested frequencies and all admitted members of one operator covariance class are obtained from one representative nonlinear trajectory by querying a scaled spectral coordinate and applying an exact congruence. Because \eqref{eq:canonical_recovery} and \eqref{eq:composed_recovery} are operator identities, the family is represented by $\{\overline{\mat{K}}_c\}$ over the class representatives instead of $\{\mat{K}_e\}$ over the original elements, with its dynamical content unchanged.

Let $N_e$ be the number of bounded elements, $N_f$ the number of requested positive-frequency grid points and $N_{\mathrm{class}}$ the number of covariance classes. The representative trajectory must cover the union of all scaled query arguments required by its members.  For a requested set $\{\Omega_j\}_{j=1}^{N_f}$, define
\begin{equation}
 \mathcal{Q}_c=
 \bigl\{a_e\Omega_j:
 c(e)=c,\ j=1,\ldots,N_f\bigr\}.
 \label{eq:representative_query_set}
\end{equation}
Equation~\eqref{eq:representative_query_set} specifies regular-grid boundary queries. Let $\mathcal F$ contain every physical positive-frequency query, including the open-first-cell frequencies $2\pi f_q^{(0)}$ used by the corresponding realization in \cref{subsec:realization}. Replacing the grid set by $\mathcal F$ gives complete boundary coverage. For requested member interior radii $\mathcal X_e\subset(0,1]$, field-transfer endpoints additionally require
\[
 \begin{aligned}
  \mathcal Q_c^{\mathrm{end}}
  ={}&\{a_e\Omega:c(e)=c,\ \Omega\in\mathcal F\}\\
    &\cup\{a_e\xi\Omega:c(e)=c,\ \xi\in\mathcal X_e,\ \Omega\in\mathcal F\}.
 \end{aligned}
\]
The representative must cover the propagation intervals between $a_e\xi\Omega$ and $a_e\Omega$ in a common-gauge transfer representation, with nonsingular source blocks and pole-free intervals for the Riccati realization used here. This can require coverage below the smallest boundary query as well as above the unscaled upper frequency when $a_e>1$.

\begin{figure}[!tb]
\centering
\captionsetup{font=footnotesize,skip=5pt}
\begin{minipage}{0.87\linewidth}
\centering
\captionsetup[subfigure]{font=theorylabel,skip=3pt,justification=centering}
\begin{subfigure}[t]{\linewidth}
\centering\includegraphics[width=\linewidth]{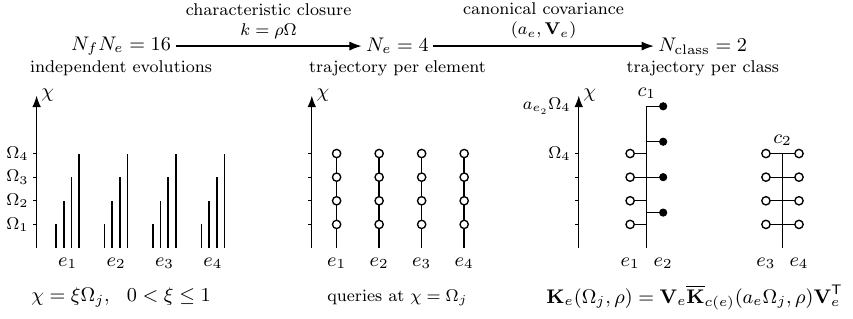}
\caption{Bounded local evolution counts.}
\end{subfigure}
\par\vspace{4pt}
\begin{subfigure}[t]{\linewidth}
\centering\includegraphics[width=\linewidth]{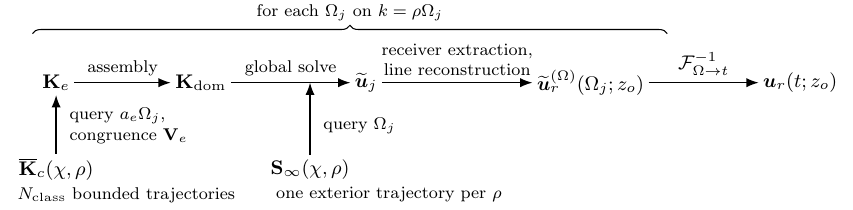}
\caption{Per-frequency recovery, solution and reconstruction.}
\end{subfigure}
\end{minipage}
\hypersetup{linkcolor=black,citecolor=black}
\caption{Composition of the two exact reductions at one signed slowness $\rho$. (a) Schematic with $N_f=N_e=4$ and $N_{\mathrm{class}}=2$, giving $16\to4\to2$ bounded evolutions; $\Omega_1,\ldots,\Omega_4$ illustrate regular-grid queries. Vertical lines are evolved trajectories: an independent radial evolution at $\Omega_j$ traverses $\chi=\xi\Omega_j\in(0,\Omega_j]$, a prefix of the element's characteristic trajectory. Circles are queries, not fresh integrations: open at $\chi=\Omega_j$, filled at the scaled coordinates $\chi=a_e\Omega_j$ of $e_2$, with $a_{e_2}=3/2$. Markers joined across a trajectory form one coincident query; $e_3$ and $e_4$ differ by a congruence with $a_e=1$. Each representative covers its member query set \eqref{eq:representative_query_set} and recovers its members by \eqref{eq:composed_recovery}. (b) At every $\Omega_j$, queries and congruences, assembly \eqref{eq:domain_assembly}, the global trace solve \eqref{eq:global_equilibrium} with the exterior impedance, receiver extraction and moving-load line reconstruction \eqref{eq:temporal_from_spatial_spectrum} remain; the time inverse uses all $\Omega_j$. Only the $N_{\mathrm{class}}$ bounded representatives and one independently initialized exterior trajectory per $\rho$ are evolved. Interior fields use \eqref{eq:interior_recovery}; their representative reuse also requires \eqref{eq:composed_field_recovery}.}
\label{fig:theory_composed}
\end{figure}

\Cref{fig:theory_composed} distinguishes evolution from queries. Independent evaluation integrates the nonlinear radial matrix equation for each $(e,\Omega_j)$ to obtain $\mat K_e(1,\Omega_j,\rho\Omega_j)$. At fixed signed $\rho$, characteristic closure makes all frequencies queries of one evolved $\chi$-trajectory per element, and elements with certified seven-coefficient covariance, compatible metadata and the stated admissible-space hypotheses share one class representative. Thus $N_fN_e\to N_e\to N_{\mathrm{class}}$ counts bounded local evolutions for the regular-grid query set. Scaled queries, member transformations, global assembly, solution and reconstruction remain, as does one independently initialized exterior trajectory per signed slowness, outside the bounded classes. A singleton serves as its own representative.

The two reductions have distinct prerequisites: the characteristic-path criterion relies on the scaling structure of the bounded operator and the ray selected by the moving load, whereas covariance is independent of moving-load kinematics and holds under the hypotheses of Section~\ref{subsec:dynamic_covariance}.

\subsection{Computational realization}
\label{subsec:realization}

The complete SBIGA solver realizes the two reductions through coefficient assembly, trajectory evolution, exterior coupling and Fourier reconstruction. The identities preserve the full-order operators of the fixed discretization; spatial approximation error and finite-tolerance realization are assessed in Section~\ref{sec:numerical_assessment}. Coefficients for every bounded element and for the exterior trace are assembled once at unit longitudinal wavenumber.  Local geometry and trace data identify candidate correspondences; exact coefficient covariance defines the operator classes, and a numerical classifier admits each member at prescribed coefficient and metadata thresholds. One centre-regular trajectory \eqref{eq:bounded_ray_riccati} is then integrated per canonical representative and signed slowness, in $\tau=\log(\chi/\chi_{\mathrm{ref}})$ with an adaptive Runge--Kutta pair; if a class contains several uniform scales, the representative is queried at the union \eqref{eq:representative_query_set} of required coordinates.  Member matrices are recovered by direct scaled-coordinate queries and the congruence in \eqref{eq:canonical_recovery}.

The exterior closure uses an outward radial coordinate and the force $\bs q_{\mathrm{out}}$ conjugate to that direction. The exterior subdomain's interface normal points towards the bounded domain, so its assembly force is $-\bs q_{\mathrm{out}}=\mat S_\infty\bs d$. For $\exp(\ii\Omega t)$, outward propagating waves have radial phase $\exp(-\ii\kappa r)$ and positive outward energy flux; evanescent waves decay. The passive exterior radiation subspace is selected by decay under limiting absorption, followed by a finite lossless limit where needed. Assume its dimension is $m=3n_\Gamma$ and its displacement block is nonsingular throughout the queried interval. Positive radial--spectral rescaling preserves this radiation selection. With $\mat S_\infty(\chi,\rho)$ in the common exterior-trace coordinates, the force reversal gives
\begin{align}
 \frac{\dd\mat{S}_\infty}{\dd\tau}
 ={}&\bigl(\mat{S}_\infty+\mat{E}_1+\chi\rho\mat{G}_3\bigr)
 \mat{E}_0^{-1}
 \bigl(\mat{S}_\infty+\mat{E}_1^{\T}-
 \chi\rho\mat{G}_3^{\T}\bigr)
 \nonumber\\
 &-\mat{E}_2-\chi\rho(\mat{G}_4-\mat{G}_4^{\T})
 -\chi^2\rho^2\mat{G}_5+\chi^2\mat{M}_0.
 \label{eq:exterior_ray_riccati}
\end{align}
The coefficient symbols refer to the assembled exterior trace tuple. For the leading state $(\bs d,\bs f)$, with $\bs f=-\bs q_{\mathrm{out}}/\chi$, the large-$\chi$ displacement--force system has matrix
\[
 \mat{\mathcal H}_\infty=
 \begin{bmatrix}
  \rho\mat E_0^{-1}\mat G_3^{\T}&-\mat E_0^{-1}\\
  \mat M_0-\rho^2\mat G_5-\rho^2\mat G_3\mat E_0^{-1}\mat G_3^{\T}
   &\rho\mat G_3\mat E_0^{-1}
 \end{bmatrix}.
\]
Its radiation subspace $[\mat Z_1^{\T},\mat Z_2^{\T}]^{\T}$ gives $\mat H_0=\mat Z_2\mat Z_1^{-1}$ and the leading algebraic equation below. The radiation subspace is extracted by ordered Schur decomposition. The radiation graph is initialized at high $\chi$ by
\begin{equation}
 \mat{S}_\infty(\chi,\rho)
 \sim\chi\mat{H}_0+\mat{H}_1+\chi^{-1}\mat{H}_2
 +\mathcal{O}(\chi^{-2}).
\end{equation}
With
\[
 \begin{aligned}
 \mat{A}_{\infty}&=\mat{H}_0+\rho\mat{G}_3,\\
 \mat{B}_{\infty}&=\mat{H}_0-\rho\mat{G}_3^{\T},
 \end{aligned}
\]
coefficient matching in \eqref{eq:exterior_ray_riccati} gives
\begin{align}
 \mat{A}_{\infty}\mat{E}_0^{-1}\mat{B}_{\infty}
 -\rho^2\mat{G}_5+\mat{M}_0&=\mat{0},
 \\
 \mat{A}_{\infty}\mat{E}_0^{-1}(\mat{H}_1+\mat{E}_1^{\T})
 +(\mat{H}_1+\mat{E}_1)\mat{E}_0^{-1}\mat{B}_{\infty}
 -\rho(\mat{G}_4-\mat{G}_4^{\T})&=\mat{H}_0,
 \\
 \mat{A}_{\infty}\mat{E}_0^{-1}\mat{H}_2
 +\mat{H}_2\mat{E}_0^{-1}\mat{B}_{\infty}
 +(\mat{H}_1+\mat{E}_1)\mat{E}_0^{-1}
 (\mat{H}_1+\mat{E}_1^{\T})-\mat{E}_2&=\mat{0}.
\end{align}
The radiation branch requires nonsingular $\mat Z_1$ and separation from the complementary subspace. For $\mat L_\infty=\mat A_\infty\mat E_0^{-1}$ and $\mat R_\infty=\mat E_0^{-1}\mat B_\infty$, unique Sylvester coefficients require $\lambda_i(\mat L_\infty)+\lambda_j(\mat R_\infty)\ne0$ for every pair. These conditions and a regular inverse-$\chi$ expansion specify the admissible slowness range; a grazing or critical state requires its own radiation-limit and initialization analysis. The implementation starts from $\chi_H\mat H_0+\mat H_1+\chi_H^{-1}\mat H_2$ at $\chi_H=20\max\chi_{\mathrm{query}}$, with an $O(\chi_H^{-2})$ initial remainder, and integrates \eqref{eq:exterior_ray_riccati} downwards adaptively. Radiation reciprocity and the Sylvester separation give $\mat H_j(-\rho)=\mat H_j(\rho)^{\T}$, $j=0,1,2$, preserving opposite-sign operator reuse.

At frequency $\Omega_j$, let $\bs U:=\widetilde{\bs u}_j\in\mathbb{C}^{N}$ collect the global physical trace coefficients. The Boolean map $\mat{A}_e\in\{0,1\}^{3r_e\times N}$ gathers the active element block, and $\mat{C}_e=\mat{C}_e^{\mathrm{s}}\otimes\mat I_3\in\mathbb{R}^{3n_e\times3r_e}$ maps that block to element-local physical B\'ezier coefficients:
\[
 \bs b_e=\mat C_e\mat A_e\bs U.
\]
The member-local dynamic stiffness $\mat K_e(\Omega_j,\rho)\in\mathbb{C}^{3n_e\times3n_e}$ has already been recovered by \eqref{eq:composed_recovery}, including its canonical transformation. The element/global trace transformation is then applied once through the following congruence and Boolean scatter:
\begin{equation}
 \mat{K}_{\mathrm{dom}}(\Omega_j,\rho)
 =\sum_{e=1}^{N_e}\mat{A}_e^{\T}\mat{C}_e^{\T}
 \mat{K}_e(\Omega_j,\rho)\mat{C}_e\mat{A}_e,
 \label{eq:domain_assembly}
\end{equation}
The exterior impedance $\mat S_\infty\in\mathbb{C}^{3n_\Gamma\times3n_\Gamma}$ is constructed directly in the common exterior-trace coordinates, with $n_\Gamma$ scalar trace coefficients. Its global assembly therefore uses only the Boolean trace map $\mat P_\Gamma\in\{0,1\}^{3n_\Gamma\times N}$, which gathers the exterior trace from $\bs U$. Because $\mat{S}_\infty$ maps this common trace to the exterior subdomain force in the assembly orientation, the physical equilibrium is
\begin{equation}
 \Bigl[\mat{K}_{\mathrm{dom}}(\Omega_j,\rho)
 +\mat{P}_\Gamma^{\T}\mat{S}_\infty(\Omega_j,\rho)
  \mat{P}_\Gamma\Bigr]\widetilde{\bs{u}}_j
 =\widetilde{\bs{f}}_j .
 \label{eq:global_equilibrium}
\end{equation}

Consider axle $\alpha$ with signed lag $\ell_{\alpha}$ from a vehicle reference.  Its physical centre is
\[
 z_{\alpha}(t)=vt-\ell_{\alpha},
\]
so a separable longitudinal footprint is $g_{z,\alpha}(z-vt+\ell_{\alpha})$. Its positive-sign spatial transform is
\[
 \widehat g_{z,\alpha}^{+}(k)=\int_{-\infty}^{\infty}
 g_{z,\alpha}(r)\e^{\ii kr}\,\dd r.
\]
Applying the forward transform \eqref{eq:fourier_forward} gives
\begin{equation}
 \widetilde{\bs{p}}_{\alpha}(x;k,\Omega)
 =2\pi Q_{\alpha} g_{x,\alpha}(x)\widehat g_{z,\alpha}^{+}(k)
 \e^{-\ii k\ell_{\alpha}}\,
 \delta(\Omega-vk)\,\bs{d}_{\alpha},
\end{equation}
where $Q_{\alpha}$ is the axle load, $\bs{d}_{\alpha}$ its direction vector, and $g_{x,\alpha}$ and $g_{z,\alpha}$ the transverse and longitudinal footprint functions. The sign of $Q_{\alpha}\bs{d}_{\alpha}$ fixes the applied traction direction.  The Dirac distribution enforces \eqref{eq:moving_load_ray}.  When the $k$ integral is collapsed,
\begin{equation}
 \delta(\Omega-vk)
 =\frac{1}{|v|}\delta\!\left(k-\frac{\Omega}{v}\right).
\end{equation}
Accordingly, the temporal spectrum at a longitudinal observation section $z=z_o$ is obtained from the spatial 2.5D solution by
\begin{equation}
 \widetilde{\bs{u}}^{(\Omega)}(\Omega;z_o)
 =\frac{1}{|v|}
 \widetilde{\bs{u}}^{(k)}
 \!\left(k=\frac{\Omega}{v},\Omega\right)
 \e^{-\ii(\Omega/v)z_o}.
 \label{eq:temporal_from_spatial_spectrum}
\end{equation}
For the reference section $z_o=0$, the last phase is unity. The direction is carried by signed $\rho$, signed $k$, the odd-$k$ operator terms and $\e^{-\ii k\ell_{\alpha}}$, so the Jacobian is the positive magnitude $1/|v|$.

For ordinary transient inversion, the temporal response spectrum is assumed locally integrable at $f=0$, with any zero-frequency distributional component treated separately. The open first cell $0<f<\Delta f$ is sampled at the Gauss--Legendre nodes $f_q^{(0)}=\Delta f\,\zeta_q$ of $0<\zeta<1$, where the superscript $(0)$ identifies the first cell, and the response is represented locally as
\begin{equation}
 \widehat{\bs{u}}_4(\zeta)
 =\bs{a}_{\log}\log\zeta
 +\sum_{m=0}^{2}\bs{a}_mT_m(2\zeta-1),
\end{equation}
with vector coefficients $\bs{a}_{\log}$ and $\bs{a}_m$ and the degree-$m$ Chebyshev polynomial $T_m$; the logarithmic term reflects the observed near-zero behaviour $\bs{u}^{(f)}(f)\sim\bs{a}_{\log}\log f$. The first-cell contribution is evaluated by product integration of the complete Fourier integrand,
\begin{equation}
 \bs{u}_0(t)=2\operatorname{Re}\left\{
 \Delta f\int_0^1\widehat{\bs{u}}_4(\zeta)
 \e^{\ii2\pi\Delta f\zeta t}\,\dd\zeta\right\}.
 \label{eq:L4_product_integration}
\end{equation}
Sections~\ref{subsec:section52_review} and~\ref{subsec:section53_road} use four nodes; Section~\ref{subsec:section54_cavities} uses five and extends the Chebyshev sum to $m=3$.

For real-frequency reconstruction, use $\mat D(-\Omega)=\mat D(\Omega)^*$ and pair $(\Omega,k)$ with $(-\Omega,-k)$, giving $\widetilde{\bs u}(-k,-\Omega)=\widetilde{\bs u}(k,\Omega)^*$. Here $*$ denotes complex conjugation. Along a moving-load ray this completion retains $\rho=k/\Omega$. The constant complex tensor defines the finite-band positive-frequency material model; a causal dispersive extension uses its frequency-dependent constitutive law. For the real-elastic Lamb contour, the reality partner is $(-\Omega^*,-k)$.

On the regular grid $f_j=j\Delta f$, $j=1,\ldots,N_f$, the trapezoidal rule on $[\Delta f,F]$, with $F=N_f\Delta f$, is combined with \eqref{eq:L4_product_integration} for the first cell, and the Hermitian-completed spectrum is inverted by the fast Fourier transform; no zero-frequency operator is evaluated.

\FloatBarrier
\section{Numerical verification and engineering applications}
\label{sec:numerical_assessment}

Independent half-space references first assess the physical response of the full bounded--exterior SBIGA formulation (Section~\ref{subsec:section51_validation}). Controlled tests then verify characteristic and canonical operator exactness, its propagation to interior physical fields and the matched computational performance (Section~\ref{subsec:section52_review}). Two road applications follow: a same-mesh material control in a heterogeneous road (Section~\ref{subsec:section53_road}) and hollow sections with exact rational cavity walls (Section~\ref{subsec:section54_cavities}).

\subsection{Independent physical validation in space and time}
\label{subsec:section51_validation}

The prescribed moving load, single and delayed Lamb sources, and buried-stress comparisons test the assembled surface response, double-spectral reconstruction and interior physical-field recovery, respectively. These straight-edged benchmarks use the unit-weight polynomial specialization of the SBIGA traces, with full-order local and exterior operators evaluated at every requested state.

\subsubsection{Prescribed moving load: Eason-type half-space reference}
\label{subsubsec:section51_eason}

An isotropic elastic half-space is loaded by one downward Gaussian surface traction travelling along $z$ at $v=60~\mathrm{m/s}$. The total force is $20~\mathrm{kN}$, with Gaussian standard deviations of $0.5~\mathrm{m}$ in both surface directions. The material has $E=108~\mathrm{MPa}$, $\nu=1/3$, and $\varrho=1800~\mathrm{kg/m^3}$. Surface receivers $R_1$ and $R_2$ lie at $x=0.5$ and $1.5~\mathrm{m}$, respectively, with $z=0$. An independently evaluated Eason-type half-space solution \citep{Eason1965MovingSurfaceForce} supplies the physical-space reference. The numerical calculation samples the prescribed moving-load line $k=\Omega/v$ and reconstructs the response over $-150\leq t\leq150~\mathrm{ms}$.

\begin{figure}[!htbp]
\centering
\begin{subfigure}[t]{0.32\linewidth}
  \centering
  \includegraphics[width=\linewidth]{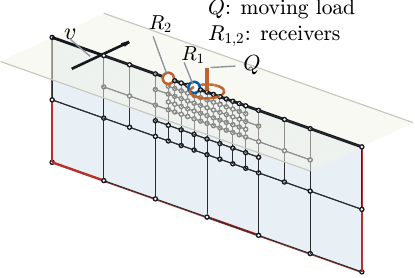}
  \caption{Mesh, load and receivers.}
  \label{fig:section51_eason_geometry}
\end{subfigure}\hfill
\begin{subfigure}[t]{0.32\linewidth}
  \centering
  \includegraphics[width=\linewidth]{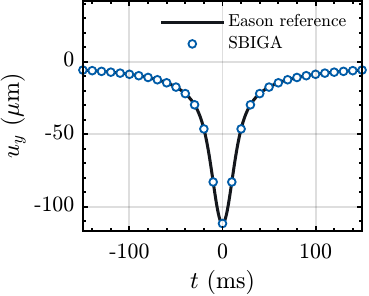}
  \caption{Response at $R_1$.}
  \label{fig:section51_eason_R1}
\end{subfigure}\hfill
\begin{subfigure}[t]{0.32\linewidth}
  \centering
  \includegraphics[width=\linewidth]{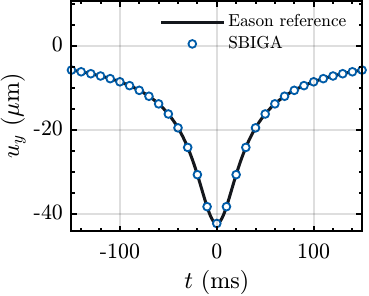}
  \caption{Response at $R_2$.}
  \label{fig:section51_eason_R2}
\end{subfigure}
\caption{Eason-type moving-load validation. Panel (a) shows the quadtree mesh beneath a translucent free surface, the downward moving load and two surface receivers. In panels (b,c), black solid curves are the independent half-space reference and blue open symbols are the full-order SBIGA reconstruction.}
\label{fig:section51_eason}
\end{figure}

The SBIGA histories reproduce the analytical time dependence and peak response at both offsets (\Cref{fig:section51_eason}), with relative $L_2$ errors of $0.0208\%$ and $0.0389\%$.

\FloatBarrier

\subsubsection{Single- and multiple-source Lamb transients}
\label{subsubsec:section51_lamb_single}

The next comparison exercises the general two-variable $(\Omega,k)$ formulation. A vertical point force with a peak amplitude of $1~\mathrm{N}$ acts at the free-surface origin of an undamped isotropic half-space. Its time profile is $\sin^4(\pi t/T_p)$ for $0\leq t\leq T_p$, zero otherwise, with $T_p=20~\mathrm{ms}$. The material has $E=50~\mathrm{MPa}$, $\nu=0.25$, $\varrho=2000~\mathrm{kg/m^3}$, and $c_s=100~\mathrm{m/s}$. The independent reference is the Kausel surface step response convolved with this prescribed finite pulse by Duhamel integration \citep{Kausel2006FundamentalSolutions} and evaluated independently in the time domain.

The three surface receivers are $R_1=(1.5,0,0)$, $R_2=(2,0,0)$, and $R_3=(1.5,0,\sqrt{1.75})~\mathrm{m}$. The last two have equal source distance but different longitudinal offsets. Thus $R_3$ specifically checks reconstruction at $z\ne0$, while the nearly identical $R_2$ and $R_3$ histories provide a rotational-consistency comparison for the vertical displacement. The numerical result integrates independent full-order responses over frequency and longitudinal wavenumber, using the same bounded and exterior equations as the moving-load calculation. A causal frequency-contour shift is used for inversion; material damping remains zero.

\begin{figure}[!htbp]
\centering
\begin{subfigure}[t]{0.32\linewidth}
  \centering\includegraphics[width=\linewidth]{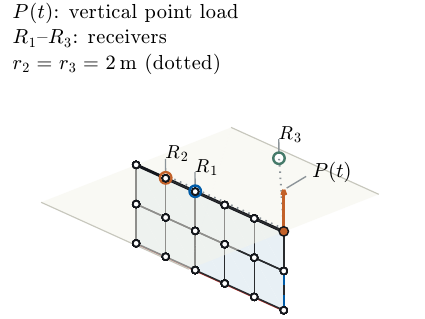}
  \caption{Bounded mesh, source and receivers.}
\end{subfigure}\hfill
\begin{subfigure}[t]{0.32\linewidth}
  \centering\includegraphics[width=\linewidth]{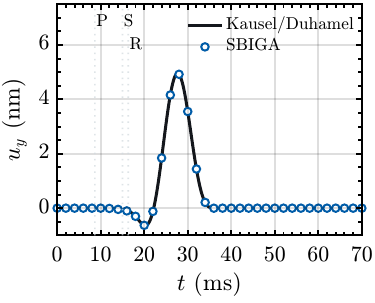}
  \caption{$R_1=(1.5,0,0)~\mathrm{m}$.}
\end{subfigure}\hfill
\begin{subfigure}[t]{0.32\linewidth}
  \centering\includegraphics[width=\linewidth]{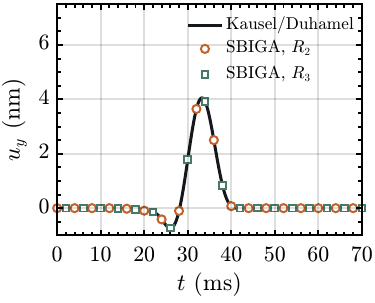}
  \caption{$R_2=(2,0,0)$, $R_3=(1.5,0,\sqrt{1.75})~\mathrm{m}$.}
\end{subfigure}
\caption{Single-source Lamb transient in an undamped elastic half-space. Black solid lines are the independent Kausel/Duhamel response; open symbols are the full-order SBIGA double-spectral reconstruction, coloured as the receivers in panel (a). In panel (b), light vertical guides mark P, S and Rayleigh travel times. In panel (c), $R_2$ and $R_3$ share one reference curve because their source distances are equal, whereas the two SBIGA histories are separate reconstructions at $z=0$ and $z=\sqrt{1.75}~\mathrm{m}$. The $R_2$ and $R_3$ markers are offset by $2~\mathrm{ms}$ for legibility; no response is shifted in time.}
\label{fig:section51_lamb_single}
\end{figure}

\Cref{fig:section51_lamb_single} shows agreement at all three receivers (relative $L_2$ errors $0.0363\%$--$0.0395\%$), including the nonzero-$z$ and equal-distance control.

\begin{figure}[!htb]
\centering
\begin{minipage}{0.84\linewidth}
\centering
\begin{subfigure}[t]{0.48\linewidth}
  \centering\includegraphics[width=\linewidth]{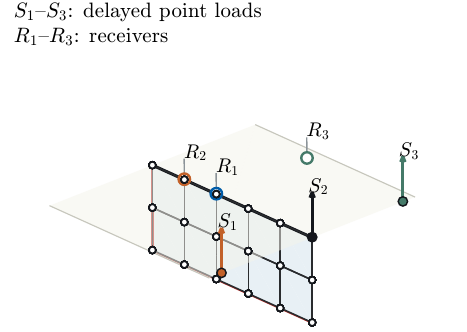}
  \caption{Bounded mesh, sources and receivers.}
\end{subfigure}\hfill
\begin{subfigure}[t]{0.48\linewidth}
  \centering\includegraphics[width=\linewidth]{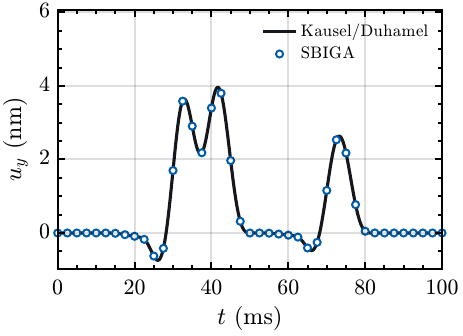}
  \caption{Total response at $R_1$.}
\end{subfigure}

\medskip
\begin{subfigure}[t]{0.48\linewidth}
  \centering\includegraphics[width=\linewidth]{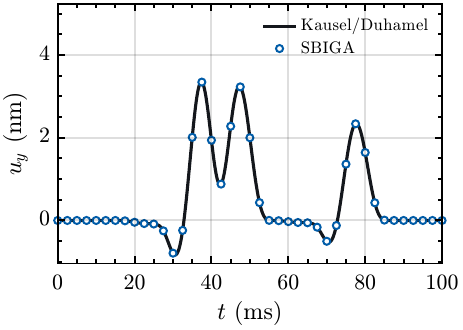}
  \caption{Response at $R_2$.}
\end{subfigure}\hfill
\begin{subfigure}[t]{0.48\linewidth}
  \centering\includegraphics[width=\linewidth]{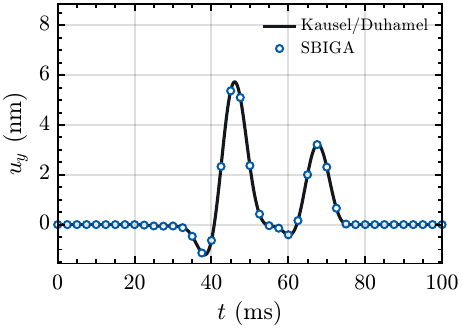}
  \caption{Response at $R_3$.}
\end{subfigure}
\end{minipage}
\caption{Delayed three-source Lamb response. In each response panel, the black solid curve is the independent Kausel/Duhamel total and the blue open circles are the directly loaded full-order SBIGA total. The early packets overlap differently at the three receivers, while a delayed third packet remains visible.}
\label{fig:section51_lamb_multi}
\end{figure}

For the delayed-source control, three stationary vertical forces act at $z=(-a,0,a)$, $a=\sqrt{1.75}~\mathrm{m}$, and $x=y=0$, with peak forces $(1,0.8,0.65)~\mathrm{N}$ and onset delays $(0,14,40)~\mathrm{ms}$. Material, $20~\mathrm{ms}$ pulse shape and receivers remain unchanged. The independent reference sums individually evaluated Kausel/Duhamel responses at the appropriate distances and delays, whereas the full-order scaled-boundary calculation combines the phase-weighted source vectors before each spectral solve.

The overlapping early packets and delayed third packet are resolved in \Cref{fig:section51_lamb_multi}, with relative $L_2$ errors of $0.0366$--$0.0459\%$. Together, \Cref{fig:section51_lamb_single,fig:section51_lamb_multi} test general double-spectral reconstruction and phase-weighted superposition of longitudinally separated delayed sources.

\FloatBarrier

\subsubsection{Interior stress recovery under the same Lamb pulse}
\label{subsubsec:section51_lamb_stress}

The same single-source pulse also tests interior stress recovery. An independent time-domain reference is obtained from Johnson's half-space Green-function derivatives \citep{Johnson1974LambGreen}, using Stump's stress construction and surface-source reciprocity \citep{Stump1984StressWaves} and convolution with the prescribed pulse.

\begin{figure}[!htbp]
\centering
\captionsetup[subfigure]{font=footnotesize,skip=2pt,justification=centering}
\begin{subfigure}[t]{0.46\linewidth}
  \centering\includegraphics[width=\linewidth]{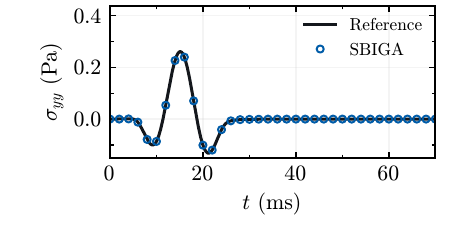}
  \caption{$\sigma_{yy}$, $d=0.12~\mathrm{m}$.}
  \label{fig:section51_lamb_stress_shallow_normal}
\end{subfigure}\hspace{0.55cm}%
\begin{subfigure}[t]{0.46\linewidth}
  \centering\includegraphics[width=\linewidth]{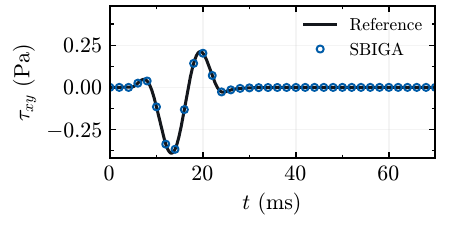}
  \caption{$\tau_{xy}$, $d=0.12~\mathrm{m}$.}
\end{subfigure}

\smallskip
\begin{subfigure}[t]{0.46\linewidth}
  \centering\includegraphics[width=\linewidth]{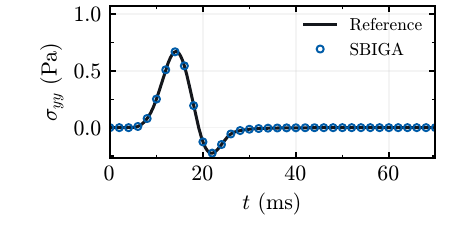}
  \caption{$\sigma_{yy}$, $d=0.57~\mathrm{m}$.}
\end{subfigure}\hspace{0.55cm}%
\begin{subfigure}[t]{0.46\linewidth}
  \centering\includegraphics[width=\linewidth]{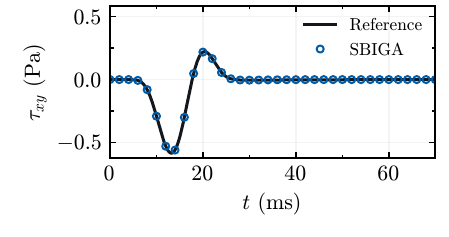}
  \caption{$\tau_{xy}$, $d=0.57~\mathrm{m}$.}
\end{subfigure}

\smallskip
\begin{subfigure}[t]{0.46\linewidth}
  \centering\includegraphics[width=\linewidth]{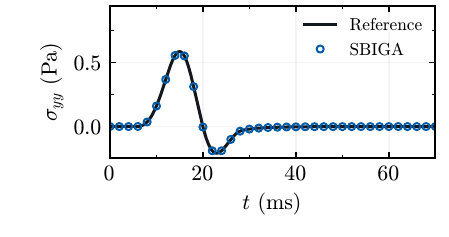}
  \caption{$\sigma_{yy}$, $d=0.80~\mathrm{m}$.}
\end{subfigure}\hspace{0.55cm}%
\begin{subfigure}[t]{0.46\linewidth}
  \centering\includegraphics[width=\linewidth]{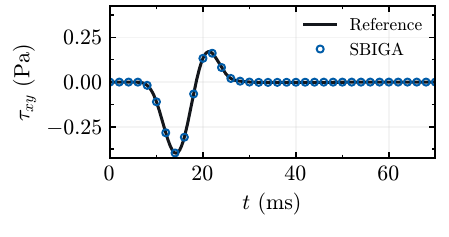}
  \caption{$\tau_{xy}$, $d=0.80~\mathrm{m}$.}
\end{subfigure}
\caption{Buried-stress comparison for the Lamb pulse in \Cref{fig:section51_lamb_single}, at $x=0.45~\mathrm{m}$ and $z=0$. Rows follow increasing depth $d=-y$; columns show signed normal and shear stress. Black curves are the independent half-space reference; blue open circles are the full-order SBIGA reconstruction.}
\label{fig:section51_lamb_stress}
\end{figure}

The reconstruction follows the reference amplitudes and the waveform changes with depth (\Cref{fig:section51_lamb_stress}), including the opposite signs of the dominant normal and shear peaks. Across all twelve buried receivers, at $x=0.45$ and $1.35~\mathrm{m}$, depths between $0.12$ and $0.8~\mathrm{m}$ and longitudinal offsets $z=0$ and $0.8~\mathrm{m}$, the dominant peak signs agree and the largest relative $L_2$ discrepancies are $0.216\%$ for $\sigma_{yy}$ and $0.184\%$ for $\tau_{xy}$. The calculation uses degree-six traces, the contour $\Omega=2\pi f-32\ii~\mathrm{s^{-1}}$ and a $600$~Hz band. Source-local mesh refinement changes the histories by less than $10^{-3}\%$, whereas extending the band from $300$ to $600$~Hz reduces the largest discrepancy from $0.35\%$ to $0.22\%$.

\begin{table}[!htbp]
\centering
\caption{Accuracy of the full-order physical-space histories. Each range spans every receiver in the corresponding comparison. For the scalar response $q$, the relative $L_2$ error is $\|q^{\mathrm{SBIGA}}-q^{\mathrm{ref}}\|_2/\|q^{\mathrm{ref}}\|_2$, and the maximum error is $\max_t|q^{\mathrm{SBIGA}}-q^{\mathrm{ref}}|/\max_t|q^{\mathrm{ref}}|$. Both are percentages; each denominator uses the same receiver and component as its numerator.}
\label{tab:section51_validation_accuracy}
\small
\begin{tabular*}{\linewidth}{@{\extracolsep{\fill}}llccc@{}}
\toprule
Response & Independent reference & $N_R$ & Rel. $L_2$ (\%) & Max. error (\%) \\
\midrule
Moving-load $u_y$ & Eason-type half-space & 2 & 0.0208--0.0389 & 0.0103--0.0320 \\
Single-source $u_y$ & Kausel/Duhamel & 3 & 0.0363--0.0395 & 0.0363--0.0401 \\
Delayed-source $u_y$ & Kausel/Duhamel sum & 3 & 0.0366--0.0459 & 0.0415--0.0492 \\
Buried $\sigma_{yy}$ & Receiver-gradient solution & 12 & 0.0048--0.2158 & 0.0078--0.2579 \\
Buried $\tau_{xy}$ & Receiver-gradient solution & 12 & 0.0053--0.1843 & 0.0043--0.2569 \\
\bottomrule
\end{tabular*}
\end{table}
\FloatBarrier

\FloatBarrier

\Cref{tab:section51_validation_accuracy} brings together the independent surface-displacement and buried-stress comparisons. Agreement of the signed interior histories extends the physical assessment to spatial derivatives and constitutive recovery.

\begingroup
\captionsetup{font=footnotesize,labelfont=normalfont,skip=6pt}
\captionsetup[subfigure]{font=footnotesize,skip=2pt,justification=centering}
\subsection{Verification and computational effect of the exact reductions}
\label{subsec:section52_review}

Whereas Section~\ref{subsec:section51_validation} assessed physical accuracy, the following comparisons test whether the two reductions preserve the full-order responses while removing repeated local evolution: each identity on complete complex dynamic-stiffness matrices, and their composition on interior physical fields and the measured cost of broadband calculations.

\subsubsection{Characteristic-path reduction}
\label{subsubsec:section52_characteristic_review}

Radial--spectral similarity predicts the same dynamic-stiffness matrix at common $(\chi,\psi)=(\xi\Omega,\xi k)$. Independent physical-$\xi$ Riccati integrations confirm full-matrix collapse for a regular polynomial operator, an irregular quadtree operator, a polynomial operator with altered material properties and a curved rational operator. The maxima are $9.23\times10^{-16}$ for the three polynomial operators and $4.79\times10^{-16}$ for the rational operator. Independent numerical derivatives satisfy the transport identity to $4.38\times10^{-10}$.

On compatible $k=\rho\Omega$ paths, independently evolved physical-radial matrices and fixed-$\rho$ trajectories agree within $1.03\times10^{-10}$ for the three polynomial operators across both slowness signs, and within $9.1\times10^{-14}$ for the rational operator (\Cref{fig:section52_path_review}(a)). On $k=\Omega/30+0.2$, the transverse term remains $0.13$--$0.38$ of the radial derivative norm while the total-path identity error stays below $1.62\times10^{-9}$. The shifted path therefore exhibits the transverse residual predicted by \eqref{eq:path_identity} (\Cref{fig:section52_path_review}(b)).

\begin{figure}[!htbp]
\centering
\begin{subfigure}[t]{8.45cm}
\vspace{0pt}\centering\includegraphics[width=\linewidth]{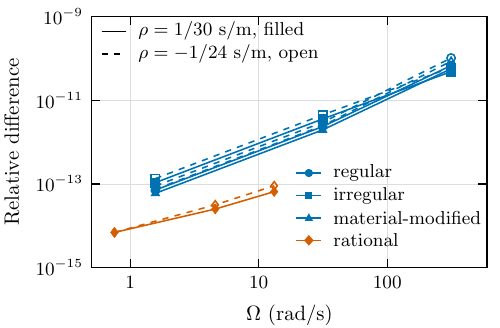}
\caption{Compatible paths: independent fixed-$\rho$ recovery.}
\end{subfigure}\hfill
\begin{subfigure}[t]{7.35cm}
\vspace{0pt}\centering\includegraphics[width=\linewidth]{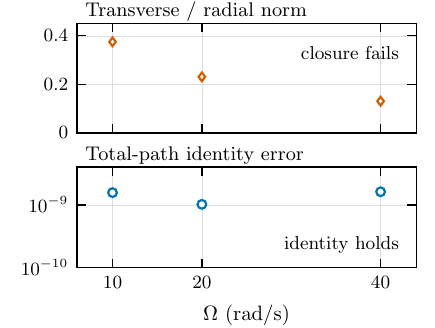}
\caption{Shifted path.}
\end{subfigure}
\caption{Characteristic closure and deliberate non-closure. (a) Independently evolved physical-radial matrices against fixed-$\rho$ trajectory recovery on $k=\rho\Omega$, $\rho=1/30$ and $-1/24~\mathrm{s/m}$, at every tested state: the three polynomial operators at $0.25$, $5$ and $50~\mathrm{Hz}$ and the rational operator at $0.12$, $0.73$ and $2.1~\mathrm{Hz}$. (b) On $k=\Omega/30+0.2~\mathrm{m^{-1}}$ at $\Omega=10$, $20$ and $40~\mathrm{rad/s}$, a finite transverse term (linear scale) accompanies a small total-path identity error (logarithmic scale); markers give maxima over the three polynomial operators.}
\label{fig:section52_path_review}
\end{figure}
\subsubsection{Canonical local-operator covariance}
\label{subsubsec:section52_covariance_review}

The canonical recovery conditions comprise all seven coefficients, compatible material and trace data, and covariant centre-regular branch selection. Translation, rotation and orientation-restored reflection satisfy the coefficient and static-branch relations to $6\times10^{-14}$, and independently evolved non-collinear $(\Omega,k)$ states and signed fixed-$\rho$ paths agree with representative recovery to $3.2\times10^{-15}$. The compatible rational family, including scale $a=1.75$, is admitted by the coefficient and metadata classifier; its fixed signed-$\rho$ recovery maximum is $9.25\times10^{-8}$.

The finite-precision checks are collected in \Cref{tab:canonical_local_certification,tab:canonical_controls}. Geometric similarity alone is insufficient for common-class membership. Altered material properties produce coefficient mismatches of $0.083$--$0.913$ against the regular operator and therefore exclude the two operators from the same canonical class. Certified recovery preserves assembled operators and observation responses in the eight-state four-layer model and the heterogeneous 616-element model (31 classes); their matrix and response maxima appear in \Cref{tab:canonical_controls}. The heterogeneous model's bounded evolution took $276.9\,\mathrm{s}$ elementwise and $21.9\,\mathrm{s}$ by class.

\begin{table}[!htb]
\centering\small
\captionsetup{font=footnotesize,skip=5pt}
\caption{Finite-precision canonical admission and independent local recovery. $r_{\mathrm{coef}}$ is the largest of the seven relative Frobenius discrepancies against \eqref{eq:canonical_coefficients}; $r_0$ checks member--representative static-branch covariance. $r_{K,2D}$ and $r_{K,\rho}$ compare independently evolved member matrices with recovery at the tested non-collinear states and fixed signed-slowness states, respectively. Values are dimensionless maxima. NT (not tested) identifies a comparison outside the test set for that row. All four cases are accepted as members under the coefficient/metadata classification criteria.}
\label{tab:canonical_local_certification}
\setlength{\tabcolsep}{3pt}
\begin{tabular*}{\linewidth}{@{\extracolsep{\fill}}lrrrr@{}}
\toprule
Case & $r_{\mathrm{coef}}$ & $r_0$ & $r_{K,2D}$ & $r_{K,\rho}$\\
\midrule
Translation & $8.895\times10^{-16}$ & $3.270\times10^{-14}$ & $1.414\times10^{-15}$ & $1.458\times10^{-15}$\\
Rotation & $2.364\times10^{-15}$ & $3.219\times10^{-14}$ & $3.144\times10^{-15}$ & $2.474\times10^{-15}$\\
Reflection & $4.143\times10^{-16}$ & $5.469\times10^{-14}$ & $1.283\times10^{-15}$ & $1.259\times10^{-15}$\\
Rational family & $6.857\times10^{-16}$ & NT & NT & $9.254\times10^{-8}$\\
\bottomrule
\end{tabular*}
\par\smallskip
\begin{minipage}{\linewidth}\footnotesize
The classifier uses $r_{\mathrm{coef}}<10^{-11}$. The four classified rational pairs include $a=1.75$, rotation, cyclic reindexing and orientation-restored reflection.
\end{minipage}
\end{table}

\begin{table}[!htb]
\centering\small
\captionsetup{font=footnotesize,skip=5pt}
\caption{Rejection controls and propagated assembly evidence. N.A. identifies a downstream comparison omitted following classification rejection. Model rows compare independent elementwise and class evaluation: $r_{K,\mathrm{dom}}$ is the maximum relative Frobenius bounded-matrix discrepancy; $r_{\mathrm{spec}}$ is the relative norm of recorded observation spectra.}
\label{tab:canonical_controls}
\setlength{\tabcolsep}{4pt}\renewcommand{\arraystretch}{1.15}
\begin{tabular*}{\linewidth}{@{\extracolsep{\fill}}>{\raggedright\arraybackslash}p{4.1cm}>{\raggedright\arraybackslash}p{5.6cm}>{\raggedright\arraybackslash}p{5.2cm}@{}}
\toprule
Case & Criterion / comparison & Recorded result\\
\midrule
\multicolumn{3}{@{}l}{\emph{Rejection controls: every candidate is rejected}}\\
Polynomial material control & Seven coefficients against regular operator & $r_q=0.083$--$0.913$\\
Rational altered weight, altered material, parameterization, extraction & Normalized weight pattern, material identity, parameterization signature, extraction signature & N.A. (metadata mismatch) in all four\\
Raw orientation reversal & Positive boundary Jacobian & N.A. ($J_b<0$)\\
\midrule
\multicolumn{3}{@{}l}{\emph{Assembled models: both within the stated tolerances}}\\
Four-layer, eight queries & $r_{K,\mathrm{dom}}<5\times10^{-7}$; $r_{\mathrm{spec}}<10^{-3}$ & $r_{K,\mathrm{dom}}=4.122\times10^{-10}$; $r_{\mathrm{spec}}=2.784\times10^{-12}$\\
616 elements, 31 classes & $r_{K,\mathrm{dom}}<5\times10^{-7}$; $r_{\mathrm{spec}}<10^{-3}$ & $r_{K,\mathrm{dom}}=3.895\times10^{-12}$; $r_{\mathrm{spec}}=1.672\times10^{-11}$\\
\bottomrule
\end{tabular*}
\par\smallskip
\begin{minipage}{\linewidth}\footnotesize
Here $r_q$ denotes an individual coefficient discrepancy, with $r_{\mathrm{coef}}=\max_q r_q$. Rejected candidates remain separate from the proposed representative class and may form distinct classes or singletons.
\end{minipage}
\end{table}

\subsubsection{Composed recovery of physical fields and computational performance}
\label{subsubsec:section52_field_review}
\label{subsubsec:section52_acceleration_review}

Under the physical-field covariance certificate, the same representative state also recovers interior displacement, strain, stress and physical traction. The first comparisons use complete complex displacement, all six engineering-strain components, all six ordinary stress components and selected physical tractions.

Characteristic recovery compares independent physical-$(\Omega,k)$ radial integration with fixed-$\rho$ characteristic $\mat K$ and shared radial-transfer recovery. Canonical recovery compares independently recovered members with representative recovery and the certified physical maps for translation, rotation, reflection, uniform scale and rational scale. An assembled test first uses the same global trace for independent elementwise and representative recovery, then the fully reduced global solution. The maxima of these comparisons are listed in \Cref{tab:section52_field_review}.

In the controlled workloads below, $N_q$ counts all physical spectral queries: $N_q-4$ regular positive-frequency states through $200~\mathrm{Hz}$ and the four open-first-cell nodes, with $N_q=8$, $32$ and $128$. The field comparison is extended to a dense transient request in the four-layer model with 160 degree-three elements and 16 certified classes, at 1280 interior locations (eight per element). It retains $u_y$, $\epsilon_{yy}$ and $\sigma_{yy}$, with their physical gradients and constitutive coupling, at every requested spectral state and in the signed time histories, and uses the shared regular state without a new radial integration for each frequency--element pair.

For each physical quantity, collected in a dense spectrum or history array $\mat A$ whose columns hold the observation points of one component, the relative norm and maximum point errors are
\begin{equation}
 E_2=\frac{\norm{\mat A-\mat A_{\rm ref}}_F}{\norm{\mat A_{\rm ref}}_F},
 \qquad
 E_\infty=\frac{\max|\mat A-\mat A_{\rm ref}|}{\max|\mat A_{\rm ref}|}.
 \label{eq:section52_dense_field_errors}
\end{equation}
The common reference amplitude in $E_\infty$ prevents a nearly vanishing local component from dominating the point-error measure. A comparison using the same solved global trace gives $7.89\times10^{-12}$, isolating the recovery from differences in the global solution. These comparisons show that the exact relations preserve spatial derivatives and transient reconstruction throughout the requested interior set; they assess numerical equivalence to independent recovery, complementing the physical-reference comparisons in Section~5.1.

\begin{table}[!htbp]
\centering\small
\caption{Maximum discrepancies in the propagation of the exact relations to physical fields. Each quantity is normalized by its own reference norm or common reference amplitude. Dense-request values cover the complete spectra and signed histories at $N_q=32,128$; the complete-component check uses 160 locations at the first and last frequencies. Values are dimensionless.}
\label{tab:section52_field_review}
\begin{tabular*}{\linewidth}{@{\extracolsep{\fill}}lll@{}}
\toprule
Verification case & Quantities checked & Maximum discrepancy\\
\midrule
Characteristic recovery & $\bs u,\bs\epsilon,\bs\sigma,\bs t$ & $6.047\times10^{-8}$\\
Polynomial field covariance & $\bs u,\bs\epsilon,\bs\sigma,\bs t$ & $2.917\times10^{-8}$\\
Rational scale covariance & $\bs u,\bs\epsilon,\bs\sigma,\bs t$ & $1.525\times10^{-8}$\\
Assembled/global recovery & $\bs u,\bs\epsilon,\bs\sigma,\bs t$ & $1.597\times10^{-10}$\\
Dense spectra and histories & $u_y,\epsilon_{yy},\sigma_{yy}$ & $1.377\times10^{-11}$\\
Complete-component check & $\bs u,\bs\epsilon,\bs\sigma,\bs t$ & $3.225\times10^{-11}$\\
\bottomrule
\end{tabular*}
\end{table}
\FloatBarrier

The computational consequence is first isolated in a five-observation workload in the four-layer model, with 160 degree-three elements and 16 certified classes. All three evaluations retain the full-order dynamic-stiffness operator: Independent evolves every bounded element at each spectral state ($160N_q$ evolutions), Characteristic uses one signed-$\rho$ trajectory per element ($160$) and Characteristic + canonical one per certified class ($16$), with exact member recovery by \eqref{eq:composed_recovery}. Single-threaded MATLAB timings share material, queries, tolerances, exterior treatment, assembly, solution and reconstruction. At $N_q=8$, $32$ and $128$, the reduced evaluations reproduce the assembled operators to within $3\times10^{-9}$ and the response spectra and histories to within $2\times10^{-11}$ (\Cref{tab:section52_matched_review}).

At $N_q=128$, characteristic recovery reduces total time from $7742.5$ to $192.9\,\mathrm{s}$. Adding canonical reuse saves a further $35.9\%$, bringing the time to $123.7\,\mathrm{s}$ (\Cref{fig:section52_acceleration_review}). The $40.1\times$ and $62.6\times$ speedups over independent evaluation depend on the model, hardware and workload.

\begingroup
\setlength{\intextsep}{6pt}
\begin{figure}[!htb]
\begin{minipage}{\linewidth}
\centering
\begin{subfigure}[t]{\FigSixWidth}
\vspace{0pt}\centering\includegraphics[width=\linewidth]{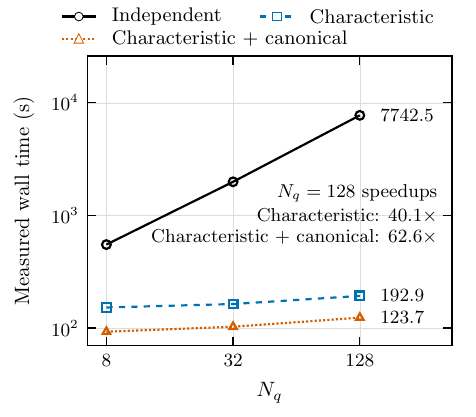}
\caption{Complete-workflow wall time.}
\end{subfigure}\hfill
\begin{subfigure}[t]{\FigSixWidth}
\vspace{0pt}\centering\includegraphics[width=\linewidth]{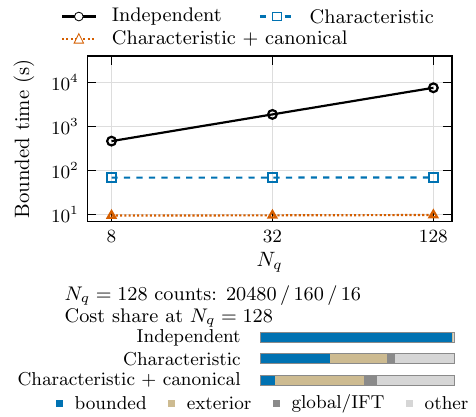}
\caption{Bounded evolution and cost shares.}
\end{subfigure}
\caption{Measured times in the four-layer model. Common exterior work remains near $56\,\mathrm{s}$; downstream work and overhead gain larger shares after bounded reduction. Global/IFT includes assembly, solution and the inverse Fourier transform (IFT); other includes preprocessing, input/output and overhead.}
\label{fig:section52_acceleration_review}
\par\vspace{3pt}
\captionsetup{type=table,skip=4pt}
\caption{Full-order bounded evolutions and measured times (s). Evolutions are the exact counts of bounded trajectory evolutions. Errors compare both characteristic strategies with independent evaluation, using the larger value. $\varepsilon_K$: maximum over queries of relative Frobenius differences between assembled bounded matrices. $\varepsilon_{\rm spec}$ and $\varepsilon_{\rm hist}$: relative Euclidean differences of complete observation-spectrum and history arrays. Workflow times include common work and overhead.}
\label{tab:section52_matched_review}
\begingroup
\fontsize{9}{10.5}\selectfont
\setlength{\tabcolsep}{2pt}
\begin{tabular*}{\linewidth}{@{\extracolsep{\fill}}lrrrrrrr@{}}
\toprule
 & & \multicolumn{2}{c}{$N_q=8$} & \multicolumn{2}{c}{$N_q=32$} & \multicolumn{2}{c}{$N_q=128$}\\
\cmidrule(lr){3-4}\cmidrule(lr){5-6}\cmidrule(l){7-8}
Strategy & Evolutions & Bounded & Workflow & Bounded & Workflow & Bounded & Workflow\\
\midrule
Independent & $160N_q$ & 468.3 & 550.9 & 1893.9 & 1989.6 & 7629.4 & 7742.5\\
Characteristic & 160 & 69.2 & 152.2 & 69.4 & 163.4 & 69.8 & 192.9\\
Characteristic + canonical & 16 & 9.6 & 92.7 & 9.6 & 102.7 & 9.8 & 123.7\\
\midrule
Maximum $\varepsilon_K$ & & \multicolumn{2}{c}{$4.12\times10^{-10}$} & \multicolumn{2}{c}{$2.03\times10^{-9}$} & \multicolumn{2}{c}{$2.64\times10^{-9}$}\\
Maximum $\varepsilon_{\rm spec}$ & & \multicolumn{2}{c}{$2.78\times10^{-12}$} & \multicolumn{2}{c}{$1.26\times10^{-11}$} & \multicolumn{2}{c}{$1.44\times10^{-11}$}\\
Maximum $\varepsilon_{\rm hist}$ & & \multicolumn{2}{c}{$2.69\times10^{-12}$} & \multicolumn{2}{c}{$1.07\times10^{-11}$} & \multicolumn{2}{c}{$1.27\times10^{-11}$}\\
\bottomrule
\end{tabular*}
\endgroup
\end{minipage}
\end{figure}
\endgroup

The dense interior request then measures the cost of retaining displacement, strain and stress throughout the transient calculation. All evaluations share the 1280 locations, spectral states, load, exterior formulation and integration controls; these controls are tighter than in the five-observation test, so the two workloads are reported separately. The independent evaluation evolves a physical-radial basis for each element and spectral state. The reduced evaluations obtain boundary operators and interior fields from the 16 shared class states, either by constructing complete field operators, by acting directly on the solved boundary vectors, or by forming only the requested operator rows.

At $N_q=128$, the complete independent calculation took $16166.7\,\mathrm{s}$, whereas the direct-action calculations had a median of $991.8\,\mathrm{s}$, about $6.1\%$ of the independent baseline (\Cref{tab:section52_dense_cost}), so the saving persists for the dense strain and stress request.

\FloatBarrier

\begin{table}[!htbp]
\centering\small
\caption{Complete elapsed times (s) for the 1280-location interior request at $N_q=128$, using single-threaded MATLAB on an Intel Core i5-14600KF. Each reduced realization was measured four times and the independent baseline once.}
\label{tab:section52_dense_cost}
\begin{tabular*}{\linewidth}{@{\extracolsep{\fill}}lcrr@{}}
\toprule
Evaluation & Repeats & Median & Observed range\\
\midrule
Independent physical basis & 1 & 16166.7 & --\\
Shared state, complete operators & 4 & 925.7 & 674.5--1213.7\\
Shared state, direct action & 4 & 991.8 & 671.6--1463.8\\
Shared state, selected rows & 4 & 804.1 & 670.9--1103.5\\
\bottomrule
\end{tabular*}
\end{table}
Direct action is adopted for subsequent calculations because it evaluates the requested components without constructing full intermediate field operators. Once bounded evolution is shared, exterior coupling and the remaining common work account for a larger fraction of the complete calculation.
\endgroup

\begingroup
\widowpenalty=10000
\clubpenalty=10000
\renewcommand{\topfraction}{0.95}
\renewcommand{\textfraction}{0.02}
\renewcommand{\floatpagefraction}{0.95}
\makeatletter\setlength{\@fptop}{0pt}\makeatother
\subsection{Broadband road response, weak-zone rehabilitation and exact reuse}
\label{subsec:section53_road}

The composed reductions expose reusable full-order dynamics in a heterogeneous road--subgrade system subjected to multi-axle passage. The $6$-m-wide road in \Cref{fig:section53_model}(a) comprises $0.2$-m pavement, $0.4$-m base and $1.0$-m upper subgrade. A fully bonded weak band occupies $-2\leq x\leq-1~\mathrm{m}$ and $-1.6\leq y\leq-0.6~\mathrm{m}$; all regions extend uniformly along $z$. Native soil surrounds the finite road layers laterally and below, and the exterior impedance represents its homogeneous radial continuation to infinity. Thus material heterogeneity remains inside the bounded cross-section. The five sets of material parameters are given in \Cref{tab:section53_materials}, with $E^*=E(1+\ii\eta)$ at positive frequency. A second, rehabilitated model replaces the complete property set $(E,\nu,\varrho,\eta)$ of the weak band (M5) with that of M3, restoring the surrounding upper subgrade while preserving geometry, mesh, loading and exterior. This idealized full replacement serves as a same-mesh material control for the weak band.

Three axles travel at $30~\mathrm{m/s}$ with forces $60/75/75~\mathrm{kN}$ and longitudinal lags $0/3.6/4.95~\mathrm{m}$ (\Cref{fig:section53_model}(c)). Each axle divides equally between Gaussian tire patches at $x=\pm0.8~\mathrm{m}$, with $\sigma_x=0.125~\mathrm{m}$ and $\sigma_z=0.100~\mathrm{m}$. The actual quadtree/S-element mesh in \Cref{fig:section53_model}(b) resolves the tire loads, material interfaces and weak band through asymmetric refinement. Its $1140$ elements give $18\,399$ degree-three global degrees of freedom. The $75$~Hz broadband request uses $\Delta f=0.03125~\mathrm{Hz}$ and $2404$ positive-frequency states, including four open-first-cell queries.

\begin{table}[!htbp]
\centering
\caption{Material data for the heterogeneous road--subgrade system.}
\label{tab:section53_materials}
\begin{tabular}{llrrrr}
\toprule
Region & Material & $E$ (MPa) & $\nu$ & $\varrho$ ($\mathrm{kg/m^3}$) & $\eta$\\
\midrule
M1 & Pavement & 5000 & 0.35 & 2400 & 0.10\\
M2 & Base & 600 & 0.30 & 2200 & 0.06\\
M3 & Upper subgrade & 220 & 0.30 & 2050 & 0.04\\
M4 & Native soil and exterior & 80 & 0.35 & 1900 & 0.02\\
M5 & Weak band & 40 & 0.38 & 1800 & 0.03\\
\bottomrule
\end{tabular}
\end{table}

\begin{figure}[!htbp]
\centering
\captionsetup[subfigure]{font=footnotesize,skip=2pt,justification=centering}
\begin{subfigure}[t]{6.56cm}
  \centering\includegraphics{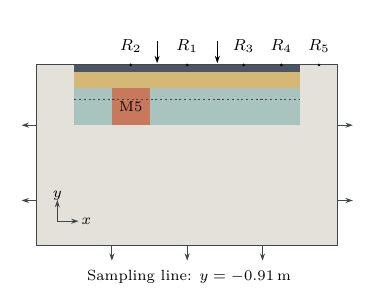}
  \caption{Road cross-section and material control.}
\end{subfigure}\hspace{0.55cm}%
\begin{subfigure}[t]{6.73cm}
  \centering\includegraphics{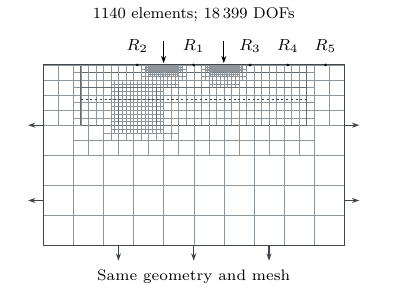}
  \caption{Actual S-element mesh.}
\end{subfigure}

\smallskip
\includegraphics{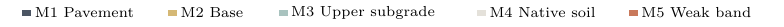}

\smallskip
\begin{subfigure}[t]{13.28cm}
  \centering\includegraphics{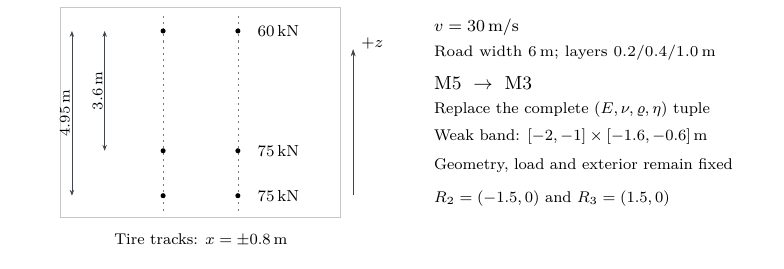}
  \caption{Moving three-axle loading (total force per axle).}
\end{subfigure}
\caption{Road model and material control. (a) Layered cross-section with the weak band M5, the surface receivers $R_1$--$R_5$ and the sampling line $y=-0.91~\mathrm{m}$; outward arrows denote the homogeneous radial continuation of the native soil. (b) Actual S-element mesh, common to the baseline and rehabilitated models. (c) Axle totals of $60/75/75~\mathrm{kN}$ at longitudinal lags $0/3.6/4.95~\mathrm{m}$, travelling along $+z$ on the tire tracks $x=\pm0.8~\mathrm{m}$.}
\label{fig:section53_model}
\end{figure}

In the baseline surface field (\Cref{fig:section53_surface}(a)), the overlapping responses of the three axles, which cross the observation section at $t=0$, $0.120$ and $0.165~\mathrm{s}$, produce the dominant passage trough; the peak displacement is $0.434~\mathrm{mm}$ at the centreline, $0.273~\mathrm{mm}$ at $x=2.5~\mathrm{m}$ and $0.208~\mathrm{mm}$ at $x=3.5~\mathrm{m}$. In panel (b), $\Delta u_y$ reaches $0.037~\mathrm{mm}$ at $x=-1~\mathrm{m}$, directly above the inner boundary of the buried band, and extends beyond the centreline, whereas a weaker change of opposite sign, $-0.009~\mathrm{mm}$, appears at $x=-3~\mathrm{m}$, $1~\mathrm{m}$ outside the surface projection of the band.

\begin{figure}[!htbp]
\centering
\captionsetup[subfigure]{font=footnotesize,skip=2pt,justification=centering}
\begin{subfigure}[t]{13.28cm}
  \centering\includegraphics{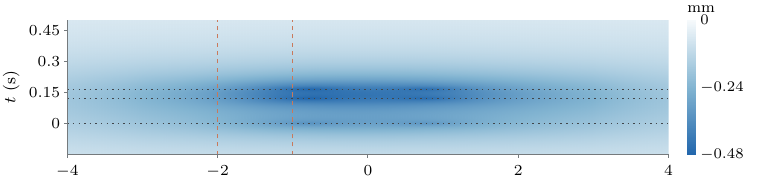}
  \caption{Baseline surface displacement $u_y^{\rm weak}(x,t)$.}
\end{subfigure}

\begin{subfigure}[t]{13.28cm}
  \centering\includegraphics{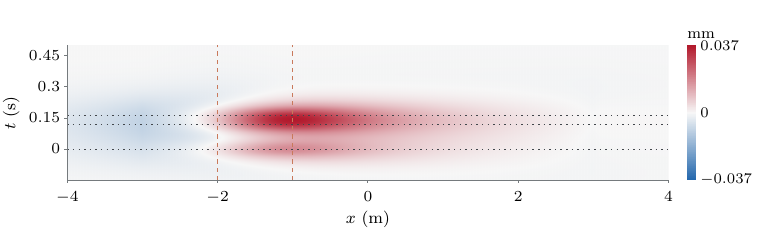}
  \caption{Surface change $\Delta u_y=u_y^{\rm rehab}-u_y^{\rm weak}$.}
\end{subfigure}

\begin{subfigure}[t]{13.28cm}
  \centering\includegraphics{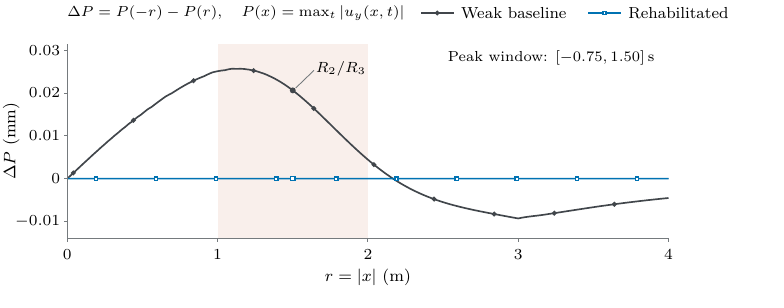}
  \caption{Mirrored peak-envelope difference $\Delta P(r)$.}
\end{subfigure}
\caption{Surface response and effect of the material replacement. (a) Signed baseline displacement $u_y^{\rm weak}(x,t)$ on a sequential scale $[-0.48,0]~\mathrm{mm}$. (b) Change $\Delta u_y=u_y^{\rm rehab}-u_y^{\rm weak}$; positive values denote a smaller downward displacement after replacement. Both maps show $t\in[-0.15,0.50]~\mathrm{s}$; dashed vertical lines mark the weak-band bounds and dotted horizontal lines the axle passages. (c) Mirrored peak-envelope difference $\Delta P(r)=P(-r)-P(r)$, where $P(x)=\max_t|u_y(x,t)|$ is taken separately for each model over the complete window $[-0.75,1.50]~\mathrm{s}$. The shaded interval is the mirror image of the weak band, and the enlarged symbols mark the receiver pair $R_2/R_3$. Because the two peaks of a pair may occur at different instants, $\Delta P$ is not an instantaneous displacement difference.}
\label{fig:section53_surface}
\end{figure}

The peak envelopes in \Cref{fig:section53_surface}(c) expose a lateral asymmetry that a centreline history would conceal: in the baseline, $\Delta P$ vanishes at $r=0$, is positive on the weak side, reaching $0.026~\mathrm{mm}$ at $r=1.1~\mathrm{m}$, and changes sign at $r\approx2.17~\mathrm{m}$. With $P_i=\max_t|u_y(R_i,t)|$, the mirrored peak asymmetry
\[
 \mathcal A=200\frac{P_2-P_3}{P_2+P_3}
\]
is $5.62\%$ for the baseline and below $2\times10^{-4}\%$ after replacement, and the rehabilitated $\Delta P$ remains below $10^{-6}~\mathrm{mm}$ at every sampled $r$. Under the common axle loading, the material replacement therefore isolates the weak-band contribution to the lateral displacement excess.

\begin{figure}[!htbp]
\centering
\captionsetup[subfigure]{font=footnotesize,skip=2pt,justification=centering}
\begin{subfigure}[t]{13.28cm}
  \centering\includegraphics{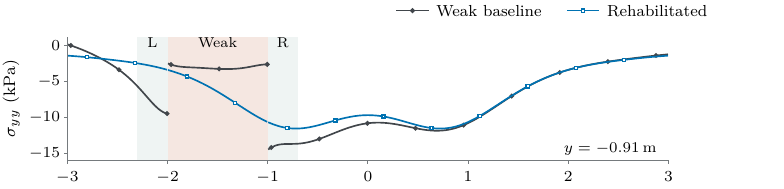}
  \caption{Stress profile at $t_*=0.13375~\mathrm{s}$.}
\end{subfigure}

\begin{subfigure}[t]{13.28cm}
  \centering\includegraphics{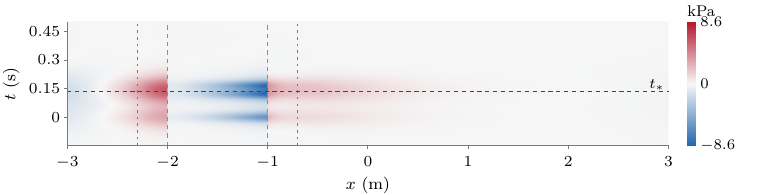}
  \caption{Stress change $\Delta\sigma_{yy}=\sigma_{yy}^{\rm rehab}-\sigma_{yy}^{\rm weak}$.}
\end{subfigure}

\begin{subfigure}[t]{6.61cm}
  \centering\includegraphics{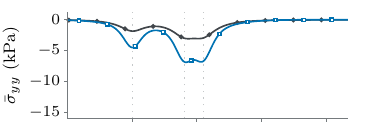}
  \caption{Weak-band mean stress.}
\end{subfigure}\hspace{0.55cm}%
\begin{subfigure}[t]{6.68cm}
  \centering\includegraphics{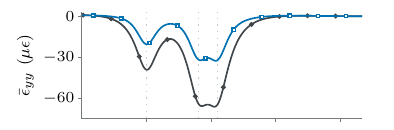}
  \caption{Weak-band mean strain.}
\end{subfigure}

\begin{subfigure}[t]{6.61cm}
  \centering\includegraphics{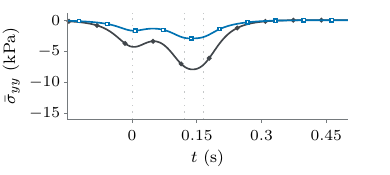}
  \caption{Left-strip mean stress.}
\end{subfigure}\hspace{0.55cm}%
\begin{subfigure}[t]{6.68cm}
  \centering\includegraphics{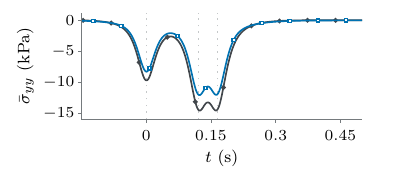}
  \caption{Right-strip mean stress.}
\end{subfigure}
\caption{Vertical normal stress and strain on the line $y=-0.91~\mathrm{m}$. (a) Profiles $\sigma_{yy}(x,t_*)$ of both models at the common time $t_*=0.13375~\mathrm{s}$; shading marks the left strip L, the weak band and the right strip R. (b) Stress change $\Delta\sigma_{yy}=\sigma_{yy}^{\rm rehab}-\sigma_{yy}^{\rm weak}$ for $t\in[-0.15,0.50]~\mathrm{s}$; dashed and dotted vertical lines mark the band and strip bounds, and the horizontal line marks $t_*$. (c--f) Gauss-weighted line means of $\sigma_{yy}$ over the weak band and the two strips, and of $\epsilon_{yy}$ over the weak band; the three stress panels share one vertical scale, and dotted lines mark the axle passages. All quantities are total three-axle responses, with compression negative.}
\label{fig:section53_interior}
\end{figure}

\Cref{fig:section53_interior} follows the same comparison into the subgrade on $y=-0.91~\mathrm{m}$, within the depth range of the weak band. Panel (a) compares the two models at the common time $t_*=0.13375~\mathrm{s}$, when the baseline centreline displacement peaks. In the baseline, vertical compression drops inside the band to $2.5$--$3.3~\mathrm{kPa}$ and rises in both neighbouring strips, to $9.5~\mathrm{kPa}$ on the left and $14.5~\mathrm{kPa}$ on the right; after replacement the band carries $3.4$--$10.6~\mathrm{kPa}$. The baseline profile jumps at the M5/M3 interfaces $x=-2$ and $-1~\mathrm{m}$, where traction continuity does not constrain $\sigma_{yy}$; in the rehabilitated model the band is M3 and its profile is continuous there. In panel (b), negative $\Delta\sigma_{yy}$ marks increased compression after replacement. The strongest changes occur near the band boundaries, with extremes of $-8.6$ and $+6.1~\mathrm{kPa}$ during the rear-axle passage, and recur more weakly when the front axle passes. Smaller changes, up to $3.2~\mathrm{kPa}$, extend just beyond the adjacent strips, and $|\Delta\sigma_{yy}|$ stays below $0.19~\mathrm{kPa}$ for $1<x\leq4~\mathrm{m}$.

The Gauss-weighted line means in panels (c)--(f) summarize the whole passage over the weak interval $[-2,-1]$ and the adjacent strips $[-2.3,-2]$ and $[-1,-0.7]~\mathrm{m}$. The weak band combines greater vertical deformation with lower local normal stress: its peak absolute mean $\sigma_{yy}$ is $3.06~\mathrm{kPa}$, compared with $6.87~\mathrm{kPa}$ after replacement, while its peak absolute mean $\epsilon_{yy}$ is $2.04$ times the rehabilitated value. The adjacent strips carry correspondingly more stress, but unequally: their peak absolute mean stress is $2.71$ times the rehabilitated value on the left and $1.21$ times on the right.

Raising the trace degree from three to four on the same mesh changes the surface $u_y$ and line $\sigma_{yy}$ and $\epsilon_{yy}$ histories by at most $0.035\%$ in relative $L_2$ norm, including the differences between the two models, and the weak-band and strip means by at most $0.018\%$. Halving the frequency spacing from $0.0625$ to $0.03125~\mathrm{Hz}$ changes the paired stress and strain histories by at most $0.071\%$, and extending the band from $75$ to $100$~Hz by less than $1.4\times10^{-5}\%$. The local material contrast and the unequal adjacent-strip response therefore persist under spatial-order and reconstruction refinement.

\begin{figure}[!tp]
\centering
\captionsetup[subfigure]{font=footnotesize,skip=2pt,justification=centering}
\begin{subfigure}[t]{13.28cm}
  \centering\includegraphics{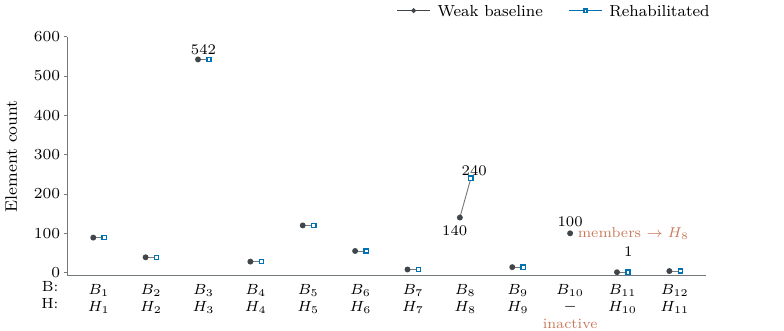}
  \caption{Element membership aligned to baseline representative IDs.}
\end{subfigure}

\begin{subfigure}[t]{13.28cm}
  \centering\includegraphics{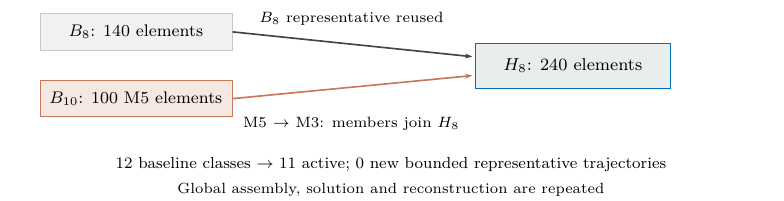}
  \caption{Members reclassified; representative library reused.}
\end{subfigure}
\caption{Class structure and cross-model reuse. (a) Element counts of the $12$ baseline classes B1--B12 and of the rehabilitated classes, aligned by the baseline representative that serves them (second label row); paired symbols compare classes served by the same representative. (b) Membership change at the weak band. The rehabilitated model has $11$ active classes and requires no new bounded representative trajectory; global assembly, solution and reconstruction are repeated.}
\label{fig:section53_reuse}
\end{figure}

On the characteristic ray $\rho=1/30~\mathrm{s/m}$ selected by the load, and under \eqref{eq:composed_recovery}, the $1140$ baseline elements form $12$ complete seven-coefficient covariance classes, preserved by the physical-field certificate and ranging from a singleton to $542$ members (\Cref{fig:section53_reuse}(a)). Despite material heterogeneity and asymmetric refinement, $12$ representative trajectories therefore replace $2404\times1140$ independent bounded evolutions.

The material replacement requires no new bounded representative trajectory: comparison of the complete coefficient, branch, trace and physical-field maps shows that all $11$ active rehabilitated classes are drawn from the baseline library. With M3 properties, the $100$ weak-band elements of B10 join the $140$ elements of B8 in class H8, served by the B8 representative (\Cref{fig:section53_reuse}(b)). The B10 representative becomes inactive; the other $11$ baseline representatives and the homogeneous exterior remain reusable.

\FloatBarrier
\endgroup

\FloatBarrier

\begingroup
\widowpenalty=10000
\clubpenalty=10000
\renewcommand{\topfraction}{0.95}
\renewcommand{\textfraction}{0.02}
\renewcommand{\floatpagefraction}{0.95}
\makeatletter\setlength{\@fptop}{0pt}\makeatother
\subsection{Curved cavity walls and three-dimensional stress redistribution in hollow road sections}
\label{subsec:section54_cavities}

Section~\ref{subsec:section53_road} varied material properties within one road mesh. Here the concrete layer of a second road model contains longitudinal cavities, whose curved walls bring exact rational boundaries into the complete bounded--exterior analysis together with material layering and local refinement. A solid section and three hollow configurations are compared under common materials and loading, from near-surface deflection to interior and cavity-wall stresses. All materials are linear and ideally bonded, and the structure is invariant along $z$.

\begin{figure}[!htbp]
\centering
\captionsetup[subfigure]{font=footnotesize,skip=2pt,justification=centering}
\begin{minipage}[b]{12.56cm}
\begin{subfigure}[b]{\linewidth}
  \centering\includegraphics{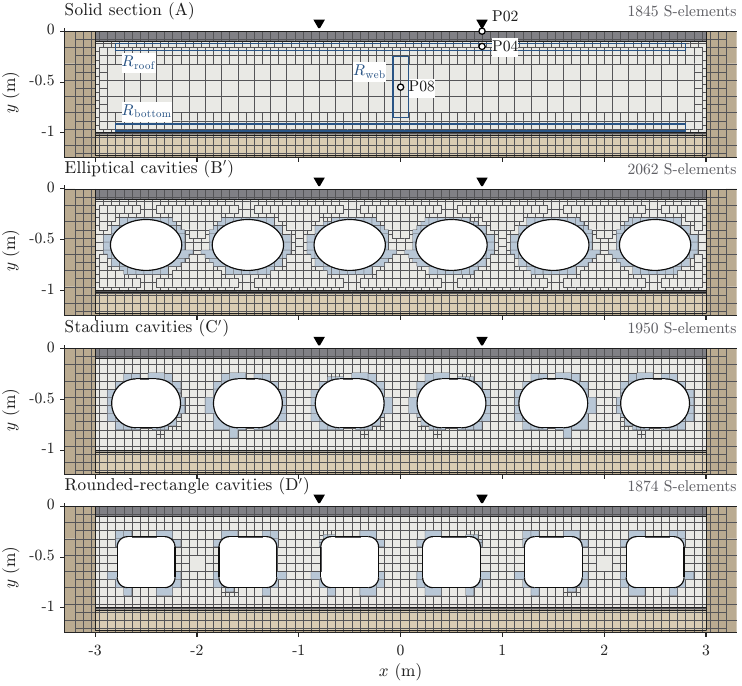}
  \caption{Complete road sections at a common scale.}
\end{subfigure}
\end{minipage}\hfill
\begin{minipage}[b][12.15cm][c]{3.95cm}
  \centering\includegraphics{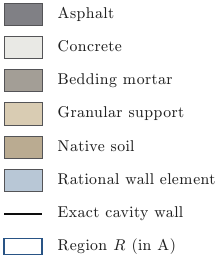}
\end{minipage}

\smallskip
\begin{subfigure}[b]{5.47cm}
  \centering\includegraphics{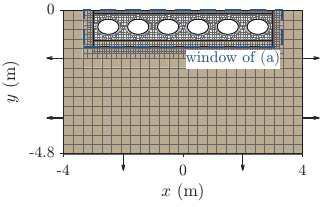}
  \caption{Bounded domain of B$'$.}
\end{subfigure}\hfill
\begin{subfigure}[b]{11.01cm}
  \centering\includegraphics{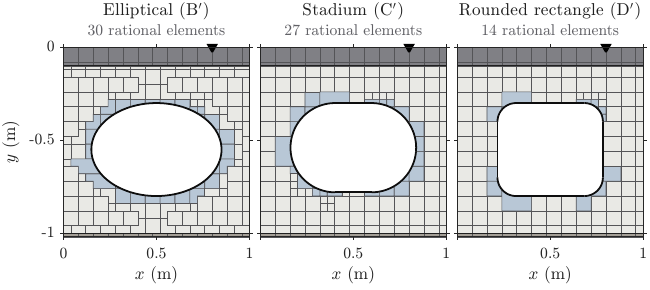}
  \caption{Cavity bays at a common scale.}
\end{subfigure}
\caption{Four road sections and their S-element meshes. (a) Complete sections at a common scale; each polygon is one S-element, blue-grey elements carry rational cavity-wall spans, and heavy lines mark material interfaces and the exact cavity walls. Triangles mark the tyre tracks at $x=\pm0.8~\mathrm{m}$; P02, P04 and P08 are receivers at $(0.8,0)$, $(0.8,-0.15)$ and $(0,-0.55)~\mathrm{m}$, and the outlined strips $R_{\mathrm{roof}}$, $R_{\mathrm{web}}$ and $R_{\mathrm{bottom}}$, drawn in A and common to all sections, are the regions of the mesh comparison. (b) Bounded domain of B$'$ with the window of (a); outward arrows denote the homogeneous radial continuation of the native soil. (c) Cavity bays of B$'$--D$'$ at a common scale, with the number of rational elements in each bay.}
\label{fig:section54_geometry}
\end{figure}

\paragraph{Sections and exact cavity boundaries}
The four sections in \Cref{fig:section54_geometry} share a $6$-m-wide road with a $0.10$-m asphalt layer, a $0.90$-m concrete layer, $0.02$~m of bedding mortar and $0.20$~m of granular support. Native soil surrounds these layers in the bounded domain of \Cref{fig:section54_geometry}(b), and the exterior impedance represents its homogeneous radial continuation. Section A is solid; sections B$'$, C$'$ and D$'$ contain six prismatic cavities with elliptical, stadium-shaped and rounded-rectangular walls, centred at $x=\pm0.5$, $\pm1.5$ and $\pm2.5~\mathrm{m}$. Every cavity has the same area, $0.2749~\mathrm{m^2}$, so each hollow section removes $30.5\%$ of the concrete. The roof is $0.20$~m thick in all hollow sections, whereas the bottom slab ($0.20$, $0.22$ and $0.20$~m) and the narrowest web ($0.300$, $0.324$ and $0.433$~m) differ among B$'$, C$'$ and D$'$. Hollowing thus changes volume, mass and stiffness together, and differences among the equal-area sections cannot be attributed to wall curvature alone. \Cref{tab:section54_model} lists the common material parameters; the asphalt and native soil are M1 and M4 of \Cref{tab:section53_materials}.

Each cavity wall consists of degree-three rational B\'ezier spans, one per element edge, in the local form \eqref{eq:rational_boundary_geometry}; they reproduce the ellipse of B$'$ and the circular arcs and straight segments of C$'$ and D$'$ exactly. Local quadtree refinement around each cavity is built on these traces (\Cref{fig:section54_geometry}(c)), and the seven-coefficient kernel of each curved-wall element is integrated with the rational basis, so wall stresses and tractions are recovered on the exact curve with its exact normal. Curved-wall elements form their own classes, and the repetition of the cavities carries over to them (\Cref{tab:section54_model}): in B$'$, $27$ of the $32$ rational classes contain one element from each of the six cavities, related by translation or reflection, and the other five group two or four elements where local refinement differs between cavities. Under \eqref{eq:composed_recovery}, one characteristic trajectory per class serves the bounded operators of all its elements at every requested state, and interior and wall fields follow from the same representative states through \eqref{eq:composed_field_recovery}.

\begin{table}[!htbp]
\centering
\caption{Materials and discretization of the four road sections, with $E^*=E(1+\ii\eta)$ at positive frequency. Degrees of freedom are degree-three global trace DOFs. Rational elements carry at least one cavity-wall span.}
\label{tab:section54_model}
\begin{tabular}{lrrrr}
\toprule
Material & $E$ (MPa) & $\nu$ & $\varrho$ ($\mathrm{kg/m^3}$) & $\eta$\\
\midrule
Asphalt & 5000 & 0.35 & 2400 & 0.10\\
Concrete & 35000 & 0.20 & 2400 & 0.02\\
Bedding mortar & 20000 & 0.20 & 2200 & 0.02\\
Granular support & 220 & 0.35 & 2100 & 0.04\\
Native soil and exterior & 80 & 0.35 & 1900 & 0.02\\
\bottomrule
\end{tabular}

\vspace{6pt}
\begin{tabular}{lrrrr}
\toprule
Section & S-elements & DOFs & Classes & Rational elements (classes)\\
\midrule
A (solid) & 1845 & 32\,187 & 24 & 0\\
B$'$ (elliptical) & 2062 & 38\,025 & 59 & 176 (32)\\
C$'$ (stadium) & 1950 & 31\,926 & 59 & 154 (35)\\
D$'$ (rounded rectangle) & 1874 & 31\,092 & 46 & 78 (18)\\
\bottomrule
\end{tabular}
\end{table}

\begin{figure}[!htbp]
\centering
\captionsetup[subfigure]{font=footnotesize,skip=2pt,justification=centering}
\begin{minipage}[t]{10.32cm}
\begin{subfigure}[t]{10.31cm}
  \centering\includegraphics{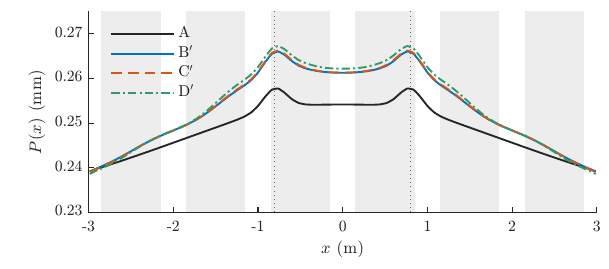}
  \caption{Envelope $P(x)$ on $y=-0.05~\mathrm{m}$.}
\end{subfigure}

\begin{subfigure}[t]{10.31cm}
  \centering\includegraphics{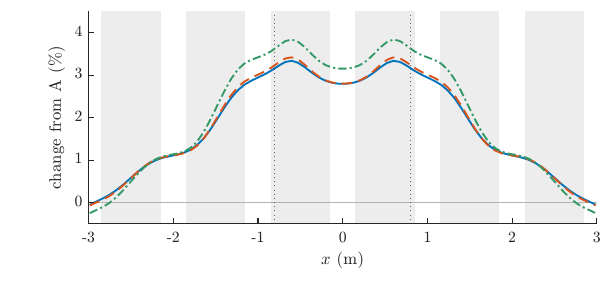}
  \caption{Change relative to A.}
\end{subfigure}
\end{minipage}\hfill
\begin{minipage}[t]{5.49cm}
\begin{subfigure}[t]{5.48cm}
  \centering\includegraphics{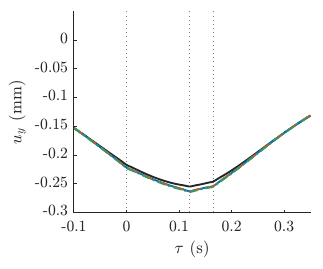}
  \caption{$u_y$ at P04.}
\end{subfigure}

\begin{subfigure}[t]{5.48cm}
  \centering\includegraphics{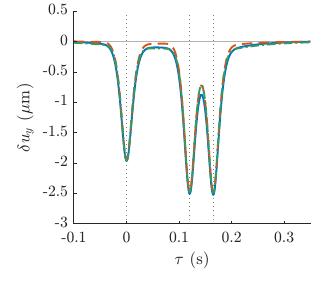}
  \caption{H4 two-point $\delta u_y$.}
\end{subfigure}
\end{minipage}
\caption{Vertical displacement in the four sections over $\tau\in[-0.25,0.60]~\mathrm{s}$. (a) Sampled envelope $P(x)=\max_\tau|u_y(x,-0.05~\mathrm{m},0,\tau)|$ on the asphalt line $y=-0.05~\mathrm{m}$; each section takes its own maximum in time. Grey bands mark the cavity positions of B$'$ and dotted lines the tyre tracks. (b) Relative change of the envelopes, $100(P_m/P_{\mathrm A}-1)$, at the native positions common to all four meshes. (c) $u_y$ at P04, $(0.8,-0.15)~\mathrm{m}$. (d) Vertical relative displacement $\delta u_y=u_y^{\mathrm c}-u_y^{\mathrm i}$ between the wall points of H4 nearest the crown ($s/L=0$) and the invert ($s/L=0.5$); negative values mean that the two points approach vertically. Dotted lines in (c,d) mark axle arrivals at $z=0$.}
\label{fig:section54_deflection}
\end{figure}

\paragraph{Loading, time convention and numerical scope}
The vehicle, tyre patches and speed are those of Section~\ref{subsec:section53_road}; the three axles reach the reference section $z=0$ at $t=0$, $0.120$ and $0.165~\mathrm{s}$, and the load selects $\rho=1/30~\mathrm{s/m}$. Because the structure is invariant along $z$ and the axle pattern translates at constant speed $v$, the response satisfies $q(x,y,z,t)=q(x,y,0,\tau)$ with $\tau=t-z/v$ \eqref{eq:temporal_from_spatial_spectrum}, so one set of section spectra yields both section snapshots and longitudinal slices. The request comprises $1200$ regular states at $\Delta f=0.125~\mathrm{Hz}$ up to $F=150~\mathrm{Hz}$ and five first-cell nodes (Section~\ref{subsec:realization}). The receiver histories are converged with respect to the frequency spacing, the first-cell representation and the quadrature order: halving the spacing from $0.25$ to $0.125~\mathrm{Hz}$, increasing the first-cell nodes from four to five and doubling the internal first-cell quadrature order each changed them by less than $2\%$ for displacement and $5\%$ for strain and stress in all four sections. Raising the upper frequency limit from $125$ to $150~\mathrm{Hz}$ changed the stress histories by at most $1.8\%$ beneath the tyre track and $0.21\%$ at the other receivers.

Local refinement of the concrete around the cavities changed the near-wall and wall stresses by at most $0.65\%$, and a refined B$'$ mesh changes the area-weighted stress norms in the roof, web and bottom strips of \Cref{fig:section54_geometry}(a) at $150~\mathrm{Hz}$ by less than $0.4\%$. At $1~\mathrm{Hz}$, arc-length-weighted wall-stress norms differ by $0.24$--$0.63\%$ from an independent finite-element reference with quadratic wall geometry and a distant fixed boundary.

\begin{figure}[!htbp]
\centering
\captionsetup[subfigure]{font=footnotesize,skip=2pt,justification=centering}
\begin{subfigure}[t]{6.08cm}
  \centering\includegraphics{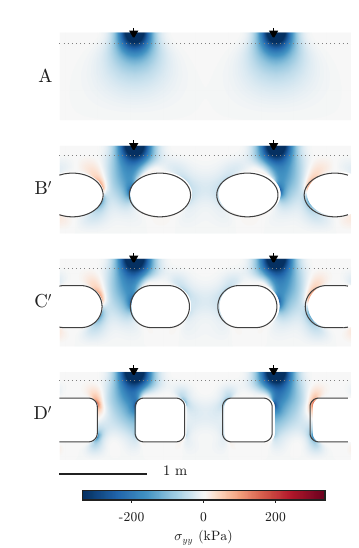}
  \caption{$\sigma_{yy}$, $\tau=0.120~\mathrm{s}$: axle 2 in the section.}
\end{subfigure}\hfill
\begin{subfigure}[t]{5.23cm}
  \centering\includegraphics{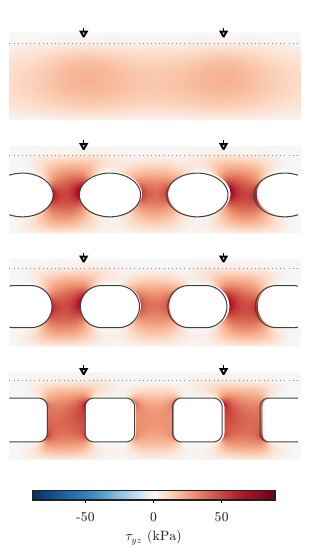}
  \caption{$\tau_{yz}$, $\tau=0.0996~\mathrm{s}$: axle 2 at $z=-0.61~\mathrm{m}$ (approaching).}
\end{subfigure}\hfill
\begin{subfigure}[t]{5.23cm}
  \centering\includegraphics{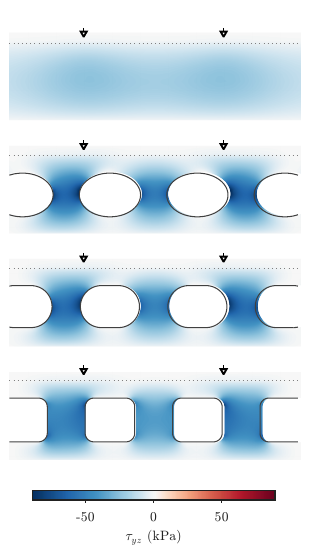}
  \caption{$\tau_{yz}$, $\tau=0.1855~\mathrm{s}$: axle 3 at $z=+0.62~\mathrm{m}$ (passed).}
\end{subfigure}
\caption{Stress in the reference section $z=0$, $x\in[-1.65,1.65]~\mathrm{m}$. (a) $\sigma_{yy}$ with the second axle in the section (filled markers). (b,c) $\tau_{yz}$; open markers indicate the tyre tracks when no axle is in the section. Dotted lines mark the asphalt--concrete interface. Fields are interpolated linearly between native values within each material. Each component uses one symmetric scale for the four sections ($\pm338$ and $\pm89~\mathrm{kPa}$); a few concrete points and parts of the asphalt saturate.}
\label{fig:section54_section_fields}
\end{figure}

\paragraph{Global deflection and local cavity deformation}
The cavities change the near-surface deflection only slightly (\Cref{fig:section54_deflection}). On the asphalt line $y=-0.05~\mathrm{m}$, the largest $|u_y|$ over the passage is $0.258~\mathrm{mm}$ in A and $0.266$--$0.267~\mathrm{mm}$ in the hollow sections, near the tyre tracks when the second axle is in the section. Relative to A, the envelope increases by at most $3.3$, $3.4$ and $3.8\%$ for B$'$, C$'$ and D$'$ above the inner cavities and by $0.5$--$0.6\%$ above the outer ones; the three equal-area sections differ from one another by less than $0.5$ percentage points. At the centreline the peak $|u_y|$ varies by only about $2\%$ from the surface to the native soil at $y=-1.30~\mathrm{m}$, consistent with a compliant support beneath stiff upper layers, and at P04 the individual axles leave only weak signatures on a broad settlement trough (\Cref{fig:section54_deflection}(c)).

The cavities themselves deform much less. The vertical approach of the crown and invert of H4 (\Cref{fig:section54_deflection}(d)) peaks near the axle arrivals, reaching $2.47$--$2.52~\mu\mathrm{m}$ under the third axle, about $1\%$ of the crown settlement, and largely recovers between them. The stresses, in contrast, change substantially at particular locations.

\paragraph{Vertical stress in the common section}
Below the roof, the cavities concentrate vertical compression in the webs, consistent with vertical load being carried around them (\Cref{fig:section54_section_fields}(a), second axle in the section). At this instant $\sigma_{yy}$ at P04, in the roof beneath the tyre track, is $-288$ to $-293~\mathrm{kPa}$ in all four sections. Deeper, the compression spreads into a broad bulb through the concrete of A, whereas in the hollow sections it concentrates in the webs and is lower above the cavity crowns, with small tensile zones on the cavity flanks. At the web centre P08, $\sigma_{yy}$ is $-18$ to $-25~\mathrm{kPa}$, against $-2.5~\mathrm{kPa}$ in A; both are small compared with the roof value, so the change is local to the web.

\begin{figure}[!htbp]
\centering
\captionsetup[subfigure]{font=footnotesize,skip=2pt,justification=centering}
\begin{subfigure}[t]{8.27cm}
  \centering\includegraphics{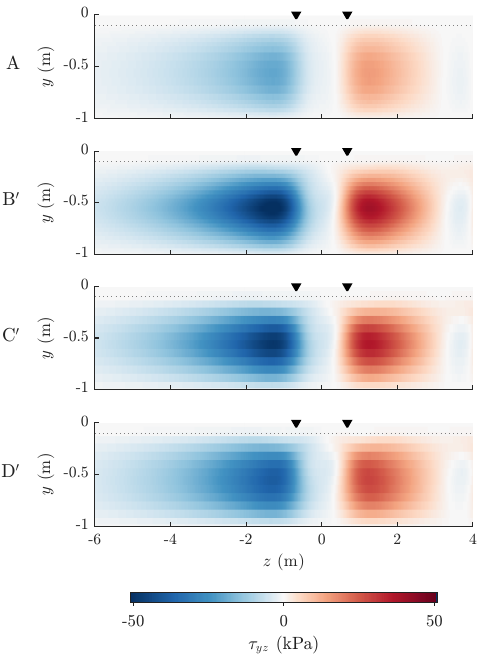}
  \caption{$\tau_{yz}$ on the web-centre plane $x=0$.}
\end{subfigure}\hfill
\begin{subfigure}[t]{7.88cm}
  \centering\includegraphics{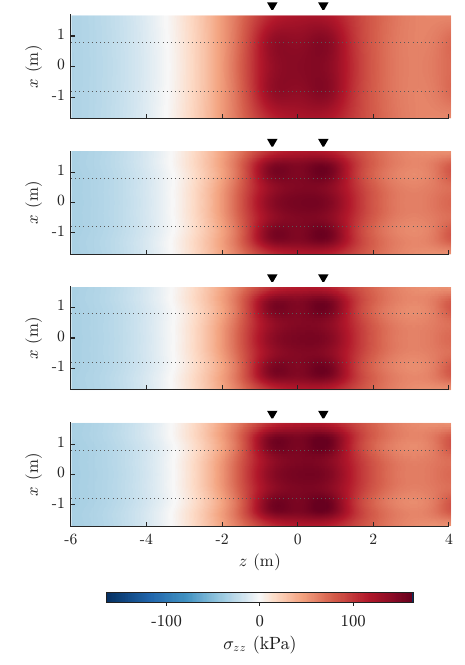}
  \caption{$\sigma_{zz}$ in the bottom slab, $y=-0.96~\mathrm{m}$.}
\end{subfigure}
\caption{Longitudinal stress distribution at $t=0.1426~\mathrm{s}$, between the rear axles. Fields follow from $q(x,y,z,t)=q(x,y,0,t-z/v)$; the vehicle moves toward $+z$. (a) $\tau_{yz}$ on the plane $x=0$ (web centre in B$'$--D$'$; solid concrete in A). (b) $\sigma_{zz}$ on the bottom-slab line $y=-0.96~\mathrm{m}$; dotted lines mark the tyre tracks. Markers give the two rear axles; the front axle is outside the window. Each cell shows one native value without spatial interpolation, so the horizontal banding in (a) reflects the native point spacing in $y$. Each panel uses one symmetric scale for the four sections.}
\label{fig:section54_longitudinal}
\end{figure}

\begin{figure}[!htbp]
\centering
\captionsetup[subfigure]{font=footnotesize,skip=2pt,justification=centering}
\begin{subfigure}[t]{4.67cm}
  \centering\includegraphics{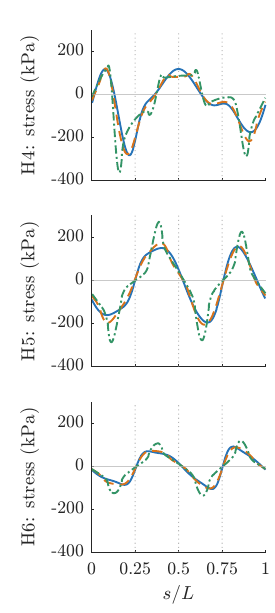}
  \caption{Hoop stress $\sigma_{tt}$.}
\end{subfigure}\hfill
\begin{subfigure}[t]{3.93cm}
  \centering\includegraphics{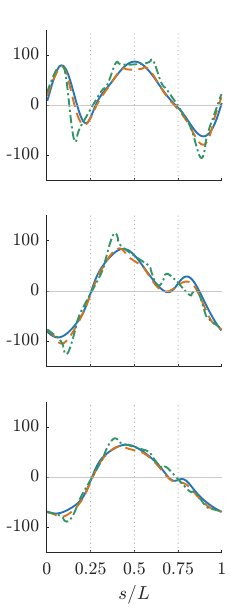}
  \caption{Longitudinal stress $\sigma_{zz}$.}
\end{subfigure}\hfill
\begin{subfigure}[t]{3.93cm}
  \centering\includegraphics{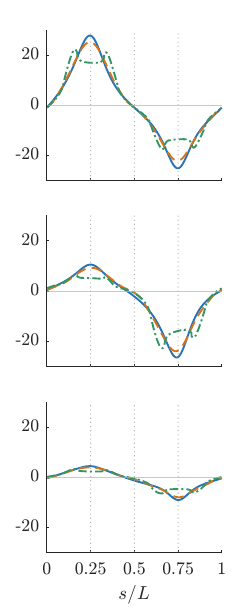}
  \caption{In-surface shear $\tau_{tz}$.}
\end{subfigure}\hfill
\begin{subfigure}[t]{3.47cm}
  \centering\includegraphics{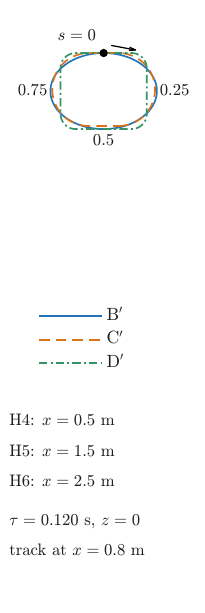}
\end{subfigure}
\caption{In-surface stresses on the walls of the three non-equivalent cavities H4 ($x=0.5~\mathrm{m}$), H5 ($x=1.5~\mathrm{m}$) and H6 ($x=2.5~\mathrm{m}$) at $z=0$ and $\tau=0.120~\mathrm{s}$. Each component uses one vertical scale for the three cavities. The arc-length coordinate $s/L$ runs clockwise from the crown ($s/L=0$) and is normalized by the perimeter of each shape, so equal $s/L$ does not denote the same angle in different shapes.}
\label{fig:section54_walls}
\end{figure}

\paragraph{Longitudinal shear in the section and along the direction of travel}
The longitudinal shear $\tau_{yz}$, which vanishes identically in plane-strain analysis, also concentrates in the webs (\Cref{fig:section54_section_fields}(b,c)). It is positive in the webs as the second axle approaches the section and reverses sign after the third axle has passed; in A the same pattern is weak and spread through the concrete. At P08 the largest $|\tau_{yz}|$ is $39$--$53~\mathrm{kPa}$ in the hollow sections, against $20~\mathrm{kPa}$ in A, in each case at the instant of \Cref{fig:section54_section_fields}(c), and the P08 history changes sign between the rear axles.

Along the direction of travel, with the two rear axles straddling the reference section (\Cref{fig:section54_longitudinal}), $\tau_{yz}$ at mid-depth of the web-centre plane changes sign between the axles, near $z\approx0.3~\mathrm{m}$, from negative behind to positive ahead. In the bottom slab, $\sigma_{zz}$ is tensile beneath the axle pair across the width shown; in the hollow sections it peaks beneath a web, at $x\approx1.04~\mathrm{m}$, whereas in A it is nearly uniform across the width.

\paragraph{Stresses on the cavity walls}
The wall hoop stress depends on cavity position (\Cref{fig:section54_walls}, second axle in the section). By symmetry, only H4, whose right shoulder lies beneath or near the tyre track, H5, beside the track, and the outer cavity H6 are shown. On H4 the hoop stress $\sigma_{tt}$ is tensile near the crown and invert and compressive on the sides, with the largest compression on the shoulder nearest the track. On H5 tensile and compressive zones alternate around the wall, with extremes on opposite diagonals; H6 shows the same alternation, weaker. The in-surface shear $\tau_{tz}$ is largest near the sides of H4 and H5 and small on H6.

At each position the three shapes give similar distributions, with arc-length root-mean-square (RMS) hoop stresses within about $10\%$: $114$--$122~\mathrm{kPa}$ on H4, $121$--$134~\mathrm{kPa}$ on H5 and $61$--$66~\mathrm{kPa}$ on H6. The hoop stress on the outer cavity is thus about half that on the inner cavities, whereas the RMS longitudinal stress $\sigma_{zz}$ is similar on all three walls ($48$--$63~\mathrm{kPa}$). Pointwise extrema differ more, most visibly on the corner arcs of D$'$; they depend on the wall discretization and are not used to compare shapes. On the traction-free walls, the recovered traction remains below $0.52\%$ of the in-surface stress norm at every sampled instant.

Within the $150$~Hz band, the cavities thus change the near-surface deflection envelope by at most $3.8\%$, whereas they concentrate vertical compression and longitudinal shear in the webs and make the wall hoop stress depend on cavity position: the surface response reflects the redistribution of internal stress only weakly.

\FloatBarrier
\endgroup

\section{Conclusions}
\label{sec:conclusions}

Two exact operator identities have been established for broadband 2.5D scaled-boundary moving-load analysis with fixed geometry and frequency-independent material data. Radial--spectral similarity of the centre-regular dynamic-stiffness branch makes constant signed-slowness rays characteristics of the operator equation; a constant-speed moving load selects such a ray, so one nonlinear trajectory provides the bounded operator at all requested frequencies. Graded covariance of the complete seven-coefficient local operator is inherited by the nonlinear two-parameter dynamic-stiffness family, so elements with compatible material and trace data and covariant regular branches share one representative trajectory. Together they remove repetition across frequencies and across related elements, so bounded evolution is performed once per covariance class with every requested full-order spectral state retained; a physical-field covariance certificate extends this reuse to interior displacement, strain and stress.

Independent half-space references confirm the computed surface displacements and buried stresses at the tested receivers, and operator, assembled-system and interior-field comparisons reproduce independent evaluation to numerical tolerances. In a matched five-observation workload, characteristic and composed recovery shortened the complete calculation by $40.1\times$ and $62.6\times$, respectively, with exterior, solution and reconstruction work common to all evaluations; the savings persisted for dense interior stress histories.

In the heterogeneous road, a same-mesh material control isolates the weak band: it deforms more while carrying lower normal stress, its adjacent strips carry unequal additional stress, and its replacement restores the mirror symmetry of the surface response. These features persist under spatial-order and reconstruction refinement, and the replacement required no new bounded trajectory.

In hollow road sections, exact rational cavity walls enter the same class construction as polynomial traces, and repeated cavities share representatives. Within a $150$~Hz finite band, equal-area cavities change the near-surface deflection envelope only slightly but concentrate vertical compression and longitudinal shear in the webs, with wall hoop stress depending on cavity position. One full-order model thus resolves interior stress redistribution that surface deflection reflects only weakly, together with longitudinal shear absent from plane-strain analysis.

\addtolength{\bibsep}{-2.5pt}
\bibliographystyle{elsarticle-num-names}
\bibliography{myRef}

\end{document}